\pdfoutput=1
\documentclass[11pt]{article}

\usepackage[T1]{fontenc}
\usepackage[a4paper,margin=29mm]{geometry}
\usepackage{amsmath,amssymb}
\usepackage{graphicx,placeins,float,pict2e}
\usepackage{needspace}
\usepackage{booktabs,tabularx}
\usepackage[font=small,labelfont=bf]{caption}

\makeatletter
\renewcommand{\@seccntformat}[1]{\csname the#1\endcsname\hskip .5em\relax}
\renewcommand{\section}{\@startsection{section}{1}{\z@}%
  {-12pt plus -4pt minus -2pt}{9pt}%
  {\normalfont\fontsize{14bp}{16bp}\bfseries\selectfont\raggedright\boldmath}}
\renewcommand{\subsection}{\@startsection{subsection}{2}{\z@}%
  {-12pt plus -4pt minus -2pt}{6pt}%
  {\normalfont\fontsize{12bp}{14bp}\bfseries\selectfont\raggedright\boldmath}}
\makeatother

\usepackage[super,sort&compress]{natbib}
\usepackage[hidelinks]{hyperref}
\providecommand{\doi}[1]{doi: \href{https://doi.org/#1}{\begingroup\urlstyle{rm}\nolinkurl{#1}\endgroup}}

\newcommand{\cgrmatharrow}[1]{\mathrel{\mathpalette\cgrsizedarrow{#1}}}
\newcommand{\cgrsizedarrow}[2]{\vcenter{\hbox{%
  \ifx#1\scriptscriptstyle\setlength{\unitlength}{.065\fontdimen6\scriptscriptfont2}%
  \else\ifx#1\scriptstyle\setlength{\unitlength}{.065\fontdimen6\scriptfont2}%
  \else\setlength{\unitlength}{.065\fontdimen6\textfont2}\fi\fi
  #2}}}
\newcommand{\cgrdrawarrow}[2]{\begin{picture}(#1,4.8)%
  #2\put(#1,2.4){\polygon*(0,0)(-4.8,2.4)(-2.4,0)(-4.8,-2.4)}%
  \end{picture}}
\newcommand{\cgrshaft}[1]{\put(0,1.9){\rule{\dimexpr#1\unitlength-2\unitlength\relax}{\unitlength}}}
\DeclareRobustCommand{\cgrto}{\cgrmatharrow{\cgrdrawarrow{16}{\cgrshaft{16}}}}
\DeclareRobustCommand{\cgrlongto}{\cgrmatharrow{\cgrdrawarrow{28}{\cgrshaft{28}}}}
\DeclareRobustCommand{\cgrdashto}{\cgrmatharrow{\cgrdrawarrow{28}{%
  \multiput(0,1.9)(5.5,0){5}{\rule{4\unitlength}{\unitlength}}}}}
\DeclareRobustCommand{\cgrup}{\cgrmatharrow{\rotatebox{90}{\cgrdrawarrow{18}{\cgrshaft{18}}}}}
\newcommand{\sg}{\operatorname{sg}}
\newcommand{\KL}{D_{\mathrm{KL}}}

\newcommand{\CE}{\operatorname{CE}}

\newcommand{\supplementarytitle}[1]{%
  \section*{#1}\addcontentsline{toc}{section}{#1}}
\newcommand{\supplementarygroup}[1]{%
  \subsection*{#1}\addcontentsline{toc}{subsection}{#1}}

\newcommand{\papertitle}[1]{Learning Renormalization Flows#1without Prior Physical Knowledge}
\title{\bfseries\papertitle{\\[2pt]}}
\author{Ruocheng Wang\textsuperscript{1,2}, Yu Cao\textsuperscript{3}, Xin Cao\textsuperscript{3} and Junchi Yan\textsuperscript{1,2,*}}
\date{}
\hypersetup{pdftitle={\papertitle{ }},pdfauthor={Ruocheng Wang, Yu Cao, Xin Cao and Junchi Yan}}

\begin{document}
\maketitle
\begin{center}
\small
\textsuperscript{1}School of Artificial Intelligence, Shanghai Jiao Tong University, Shanghai 200230, China\\
\textsuperscript{2}Shanghai Innovation Institute, Shanghai 200231, China\\
\textsuperscript{3}School of Physics and Astronomy, Shanghai Jiao Tong University, Shanghai 200240, China\\
\textsuperscript{*}Correspondence: \href{mailto:yanjunchi@sjtu.edu.cn}{yanjunchi@sjtu.edu.cn}.
\end{center}

\begin{abstract}
\noindent
Renormalization-group analysis reveals how collective order and phase transitions emerge from microscopic fluctuations, yet applying it typically requires prescribing an order parameter, a Hamiltonian or temperature-labelled data. Existing machine-learning approaches reduce this dependence, but inferring a flow still relies on preselected observables or labelled ensembles. Here we introduce an unsupervised framework for real-space renormalization-group analysis of unlabelled equilibrium ensembles. Guided by the principle that relevant collective fields sustain long-range fluctuations, this framework maps groups of configurations onto unit-sphere local fields by maximising within-preparation connected spatial covariance across distant sites, isolating collective correlations while rejecting uniform offsets. Parameter-free spherical block averaging coarse-grains these fields, and a learned low-dimensional flow tracks their evolution across scales to identify candidate phase boundaries. From unlabelled ensembles alone, the framework selects the local spin in the Ising ferromagnet and the replica overlap in the three-dimensional Edwards--Anderson spin glass. Without retraining, it predicts the flow direction on a larger Ising lattice and distinguishes glass-like and paramagnetic regimes in an unseen spin-glass bond realisation. In raw video microscopy of a quasi-two-dimensional attractive colloidal monolayer, it spontaneously recovers sixfold bond-orientational order and resolves the melting transition without particle tracking.
\end{abstract}

\begin{quote}
\end{quote}

\section{Introduction}

The renormalization group (RG) relates microscopic fluctuations to collective order by following a system over successively longer distances. As coarse-graining reduces the influence of irrelevant couplings, the long-distance correlations that distinguish phases become apparent\cite{kadanoff1966scaling,wilson1974renormalization}. Self-propelled spheres can separate into dense and dilute regions even when they interact only through repulsion. In three dimensions, an RG analysis of their density fluctuations predicts the static critical scaling of an equilibrium liquid--gas transition, in agreement with particle simulations\cite{feng2025criticalmips}. In wild midge swarms, an RG theory that accounts for self-propulsion and the inertia of turning predicts how the lifetime of correlated motion grows with its spatial extent, in agreement with field measurements\cite{cavagna2023naturalswarms}. Both analyses begin by choosing collective fields and writing equations for their fluctuations. In an unfamiliar system, identifying those fields from observations is itself a physical problem.

Machine learning offers a new approach to RG analysis. Hou and You inferred flows within a parameterised family of lattice Hamiltonians\cite{hou2023mlrg}. Working in preselected coupling spaces, Chung and Kao tracked effective spin interactions in the Ising model, and Zhao and colleagues followed the quadratic and quartic couplings in two-dimensional \(\phi^4\) theory\cite{chung2021neural,zhao2026rgflow}. Real-space mutual information (RSMI) identifies coarse variables that retain information about a distant region\cite{kochjanusz2018mutual,lenggenhager2020optimal}. Using real-space mutual information neural estimation (RSMI-NE), G\"okmen and colleagues recovered an orientational observable in interacting dimer coverings\cite{gokmen2021statistical,gokmen2021symmetries}. In these formulations, each local measurement acts on a single configuration, so measuring replica overlap requires supplying paired snapshots as input. A coarse-graining rule also leaves open which coordinate to follow across scales. Although these approaches reduce reliance on problem-specific prior knowledge, inferring the RG flow still requires choices such as which correlation function to use to calibrate the effective temperature or what form to assume for the governing equations. For a black-box system whose governing equations are unknown, these formulations therefore cannot infer the flow from ensemble data alone.

To address this gap, we introduce correlation-guided renormalization (CGR), an unsupervised machine-learning framework for RG analysis. Without a specified Hamiltonian or candidate order parameter, it is empirically shown that CGR can identify signatures of phase transitions and recover order parameters known from physical theory. Its input consists of equilibrium ensembles without control-parameter labels. Within each ensemble, CGR groups registered snapshots and learns a local spherical field map from each group. A variational autoencoder assigns the field ensemble a latent coordinate \(g\) at each successive stage of coarse-graining, allowing us to track its RG flow (Fig.~\ref{fig:framework}). We test the fields selected in the Ising ferromagnet and the spin glass, then examine how their frozen flows generalise to a larger Ising lattice and a new spin-glass bond realisation. Alongside discrete and continuous lattice configurations, CGR extends directly to raw experimental imaging data, which we test on video microscopy of a quasi-two-dimensional attractive colloidal monolayer to recover sixfold bond-orientational order and locate its melting transition without particle tracking.

\section{The CGR architecture}

\begin{figure}[!t]
 \centering
 \includegraphics[width=.99\linewidth]{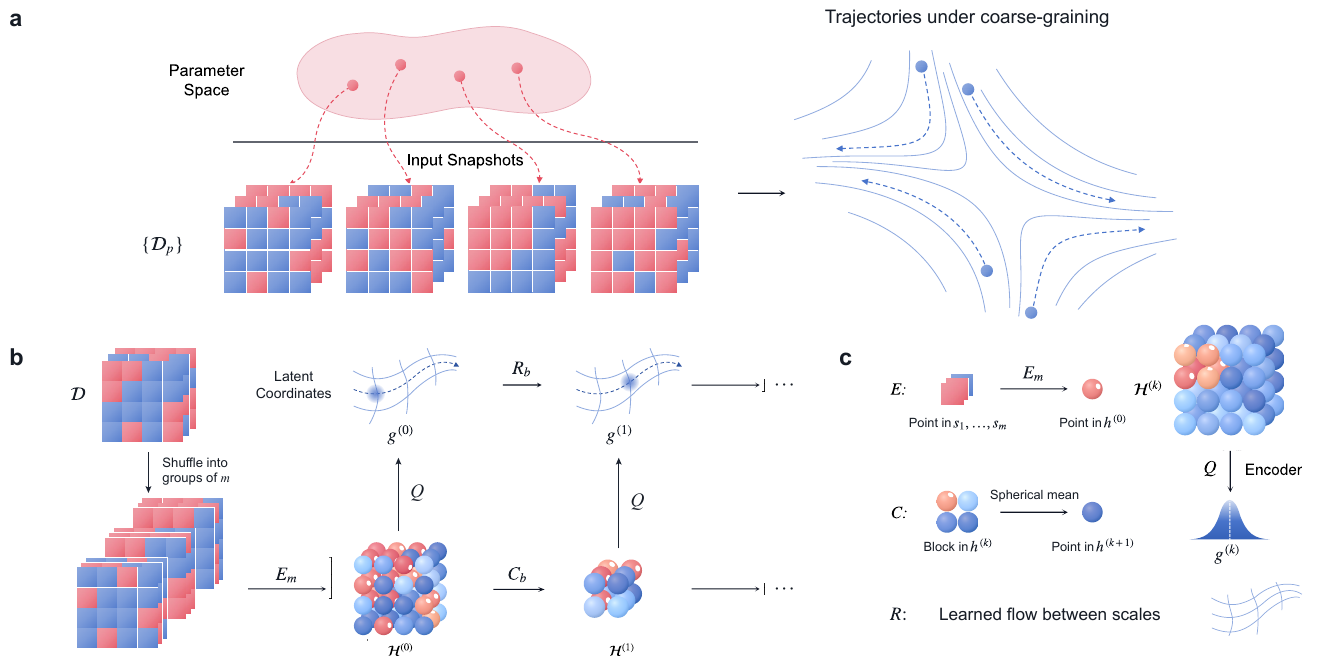}
 \caption{\textbf{Spatial correlations guide the choice of a local field whose evolution can be followed under coarse-graining.}
 \textbf{a} Each point in parameter space denotes a preparation \(p\) that supplies a snapshot ensemble \(\mathcal D_p\). The trajectories illustrate how nearby preparations can approach a common region under blocking and then separate along an unstable direction.
 \textbf{b} For flow fitting, snapshots from each trajectory in \(\mathcal D\) are shuffled into disjoint, ordered groups of \(m\). Applying \(E_m\) to every group produces the field ensemble \(\mathcal H^{(0)}\). Along the lower row \(C_b\) blocks each map in real space. The upward arrows give the measured coordinates \(g^{(k)}\). Along the upper row \(R_b\) predicts the next coordinate from the current one.
 \textbf{c} \(E_m\) reads the same site across the \(m\) snapshots \(s_1,\ldots,s_m\) to form the unit-sphere local field value \(h_i^{(0)}\in S^{d-1}\) (depicted as a sphere whose colour and directional white dot, visible on the front hemisphere, indicate direction on the sphere). The parameter-free spherical block mean \(C_b\) replaces a block in \(h^{(k)}\) by its normalised mean in \(h^{(k+1)}\). \(Q\) reads a field ensemble at depth \(k\) and returns its coordinate \(g^{(k)}\). \(R_b\) advances this coordinate by one blocking step.}
 \label{fig:framework}
\end{figure}

We consider a collection of equilibrium ensembles \(\{\mathcal D_p\}\) sampled across a space of one or more preparation parameters (Fig.~\ref{fig:framework}a). Each ensemble contains spatially registered snapshots from one preparation. The index \(p\) identifies which snapshots belong together, while the parameter values remain unknown to CGR.

To construct the field ensembles for flow fitting, we shuffle the snapshots within each trajectory in \(\mathcal D\) and divide them into disjoint, ordered groups of \(m\). For each group, a local encoder \(E_m\) compresses the observations at the same site \(i\) across the snapshots into a unit vector on the \((d-1)\)-sphere \(S^{d-1}\) (we use \(d=4\), i.e.\ \(S^3\), throughout),
\begin{equation}
 h_i=E_m\bigl(s_1(i),\ldots,s_m(i)\bigr)\in S^{d-1}.
 \label{eq:local_field_map}
\end{equation}
Here \(s_j(i)\) denotes the local observation in snapshot \(j\), such as a lattice spin, a planar spin vector or a local image patch in an experimental micrograph. We fix the number of available snapshots \(m\) before each fit, and the data determine which of these inputs contribute to \(h_i\). Applying the same encoder at every site gives one spherical field map \(h\) per group at the original spatial resolution. The maps from all groups in the ensemble form \(\mathcal H^{(0)}\) (Fig.~\ref{fig:framework}b).

We train \(E_m\) using the same long-distance spatial prediction principle that underlies real-space mutual information (RSMI)\cite{kochjanusz2018mutual,lenggenhager2020optimal}, adapted to continuous spherical fields. In the original RSMI formulation, a map compresses a spatial block within one snapshot into a coarse variable. Here the encoder acts across snapshots at fixed spatial resolution, allowing a single observation and a relation between snapshots, such as agreement between two spins, to compete under the same criterion. On the training ensembles, we train \(E_m\) to maximise the within-preparation connected spatial covariance between \(h_i\) and \(h_{i+r\hat\delta}\) averaged over the separations tested, subtracting each preparation's own ensemble mean so that spatially uniform preparation-level descriptors (such as local energy or illumination drift) cannot contribute to spatial covariance, together with a quadratic penalty on the global mean vector to prevent trivial collapse onto a constant direction.

We then freeze the encoder and coarse-grain each field map with a single, parameter-free kernel \(C_b\) (Fig.~\ref{fig:framework}c). Mapping local observations onto the unit sphere ensures that blocking preserves unit norm without a separate amplitude rescaling while accommodating discrete (\(\mathbb Z_2\)), planar (\(O(2)\)) and higher-symmetry order parameters within one architecture. Each block of linear size \(b\) contributes its normalised spherical block mean, which reduces identically to majority voting when the learned field collapses onto an antipodal pair \(S^0\subset S^{d-1}\) and to the circular mean when it lies on an equator \(S^1\subset S^{d-1}\). After \(k\) steps, the resulting maps form the field ensemble \(\mathcal H^{(k)}\). We evaluate this unified spherical representation on the planar XY model in Supplementary Section~\ref{sec:xy_orientation}.

At every resolution, the same variational autoencoder learns a coordinate for the ensemble. We split the maps from one preparation into two disjoint halves and keep this split across scales. The ensemble encoder \(Q\) maps the local soft-alignment pattern frequencies in each half to a Gaussian posterior. From a sample drawn from either posterior, the decoder predicts the pattern frequencies in the other half. This reconstruction task favours features shared by different samples from the same preparation. To follow the flow without introducing noise from posterior sampling, we average the two posterior means to obtain the \(d_g\)-dimensional coordinate \(g^{(k)}=Q(\mathcal H^{(k)})\).

Successive blocking steps trace a trajectory in coordinate space for each preparation. We fit a single velocity field to these trajectories across all training preparations using a neural ordinary differential equation. Integrating the field over an interval \(\log b\) in logarithmic length scale gives the one-step map \(R_b\). On held-out ensembles, we compare the coordinate measured after blocking with the prediction from the preceding coordinate,
\begin{equation}
 g^{(k+1)}
 = Q\!\left(C_b\mathcal H^{(k)}\right)
 \;\simeq\;R_b\!\left(Q(\mathcal H^{(k)})\right).
 \label{eq:architecture_flow}
\end{equation}
Iterating \(R_b\) tests how well the same flow predicts changes over several scales. Its fixed points and their stability identify where nearby trajectories converge or separate under coarse-graining. A repelling fixed point in a reduced flow identifies a candidate phase boundary; because explicit symmetry-breaking perturbations can also generate repelling directions without a thermodynamic singularity, we pair flow stability with physical consistency diagnostics---examining the preparation-wise mean field, the scale dependence of connected spatial correlations, and multidimensional flow stability where multiple perturbations are accessible (Supplementary Section~\ref{sec:explicit_field_controls}).

CGR follows the logic of a conventional RG analysis. Physicists often draw on experience and observations of microscopic configurations to propose an order parameter and then derive the RG transformation analytically. In CGR, long-range spatial covariance guides the choice of a local field, and neural networks learn a coordinate for the field ensemble and its flow across scales. In our view, this division of labour distinguishes CGR from many applications of machine learning to RG. It illustrates a broader strategy for scientific discovery in which we preserve the basic structure of a theoretical analysis and use machine learning to infer from observations which quantities to follow and how they evolve.

\section{Results}

\subsection{Ising magnetisation}

\begin{figure}[!t]
 \centering
 \includegraphics[width=.99\linewidth]{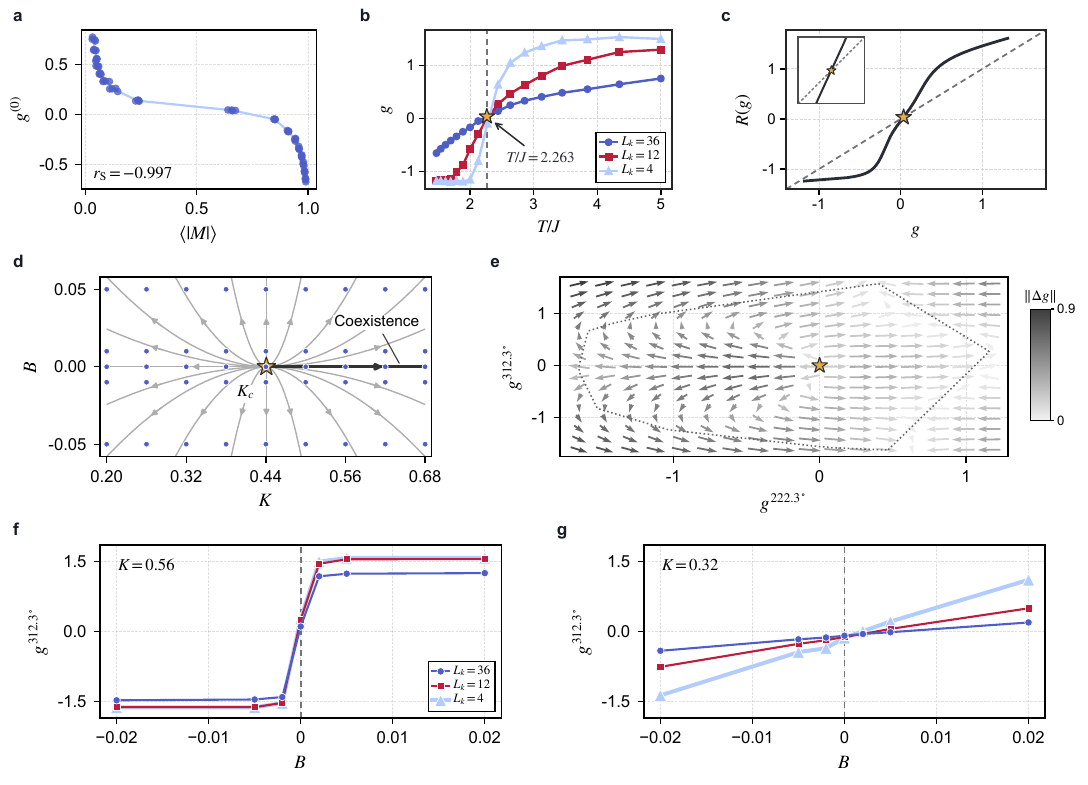}
 \caption{\textbf{Magnetic order and field reversal in the Ising model.}
 \textbf{a} Zero-field \(g^{(0)}\) versus mean absolute magnetisation for independent trajectories. Points show individual trajectories and the line joins the means at each coupling. The Spearman correlation is computed across trajectories.
 \textbf{b} Mean coordinate at three resolutions. The vertical dashed line and star mark the microscopic repeller crossing (\(T/J=2.263\), matching Onsager's \(T_c/J\simeq2.269\)).
 \textbf{c} Fitted map \(R_3\) and identity (dashed). The inset magnifies the repeller (star).
 \textbf{d} Training points (blue) and schematic flow (grey) near the end of the coexistence line (black).
 \textbf{e} Learned flow in rotated coordinates \(g^\theta=(g_1-g_1^*)\cos\theta+(g_2-g_2^*)\sin\theta\) centred on the repeller \(g^*\). Darker arrows indicate larger displacements. The dotted contour encloses the training inputs.
 \textbf{f,g} Vertical coordinate in \textbf{e} versus field below and above \(T_c\), respectively. Points and bars give trajectory means and ranges. We use \(m=1\) and a scalar (\textbf{a--c}) or two-component (\textbf{d--g}) coordinate.}
 \label{fig:ising_order}
\end{figure}

In the square-lattice Ising ferromagnet, a single snapshot suffices to reveal magnetic order. The spatial average of the spins gives the magnetisation \(M=N^{-1}\sum_i s(i)\). For a single snapshot at zero field, the learned spherical encoder maps the two spin states onto antipodal points on \(S^3\), reproducing the local spin up to sign.

At zero field the two ordered states are equally probable. As the spins align, the mean absolute magnetisation increases and \(g\) decreases (Fig.~\ref{fig:ising_order}a). Away from the critical region, blocking generally lowers \(g\) on the ordered side and raises it on the disordered side. The three curves nearly coincide at the transition (Fig.~\ref{fig:ising_order}b). The fit at \(m=1\) yields a repeller (Fig.~\ref{fig:ising_order}c). The microscopic coordinate reaches it at \(K=J/T\simeq0.442\), close to Onsager's result \(K_c\simeq0.441\)\cite{onsager1944crystal}.


The zero-field critical point terminates a line of first-order transitions (Fig.~\ref{fig:ising_order}d). In the thermodynamic limit, the magnetisation jumps as the field changes sign below \(T_c\) and varies smoothly above it\cite{lee1952ising,fisher1982firstorder}. Although neither the coupling \(K\) nor the magnetic field \(B\) was supplied as a training label, the fit yielded a two-dimensional flow with a single repeller inside the region covered by the training ensembles (Fig.~\ref{fig:ising_order}e). The linearised flow expands along two distinct directions at this point, with a larger multiplier along the thermal perturbation (\(4.24\pm0.88\)) than along the magnetic perturbation (\(1.42\pm0.09\)) across five fits. This ordering reflects the fact that the scale-shared coordinate tracks unit-normalised local observables rather than bare Hamiltonian couplings, so the magnetic channel amplifies at the spin-scaling factor rather than the bare field eigenvalue (Supplementary Section~\ref{sec:heldout_checks}). By contrast, restricting the two-dimensional \((K,B)\) scan to the high-temperature paramagnetic regime (\(K\in[0,0.32]\)) yields zero two-dimensional repellers and instead recovers a saddle point near \(K=B=0\) (Supplementary Section~\ref{sec:explicit_field_controls}).

At weak fields withheld from training, the vertical coordinate in Fig.~\ref{fig:ising_order}e switches sharply between two plateaux below \(T_c\) and varies smoothly above it (Fig.~\ref{fig:ising_order}f,g). This holds at all three resolutions. The low-temperature snapshots explain the sharp response. Even at zero field, the spins are strongly aligned. A weak field changes which of the two ordered states predominates.

\subsection{Spin-glass overlap}

\begin{figure}[!t]
 \centering
 \includegraphics[width=.99\linewidth]{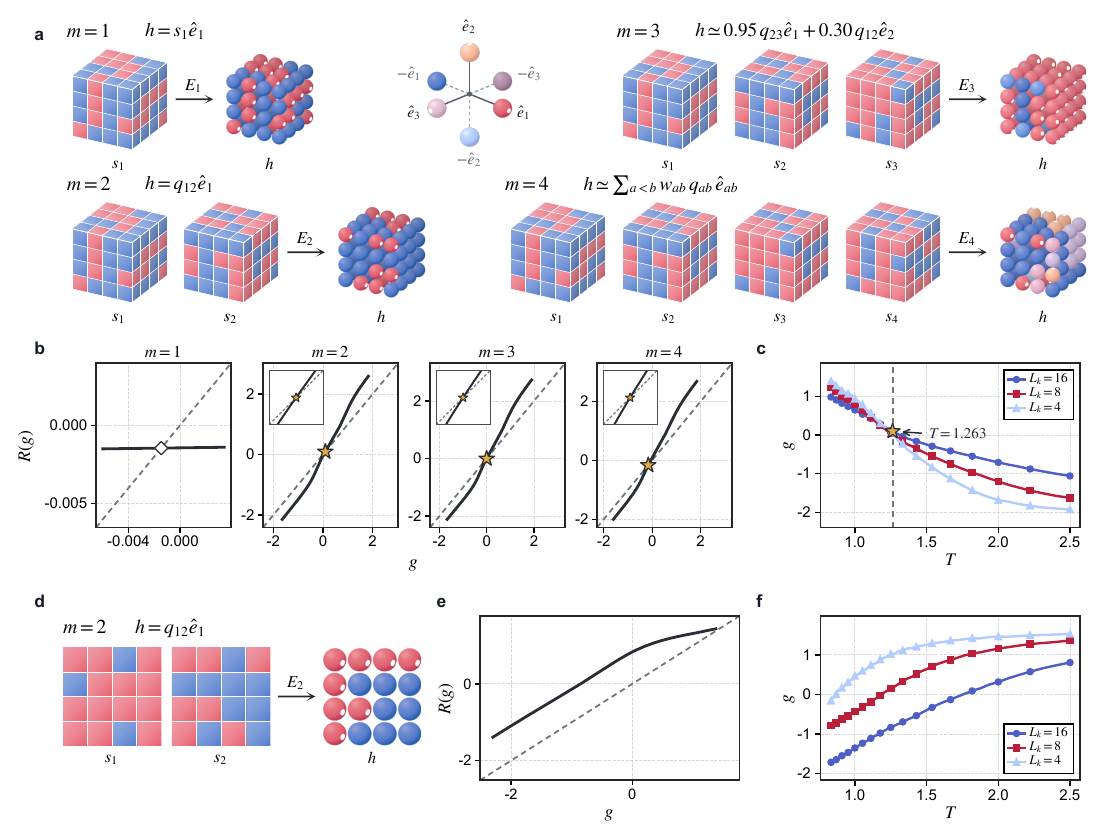}
 \caption{\textbf{Scale flows of the overlap field in three and two dimensions.}
 \textbf{a} Local spherical fields learned on the cubic lattice from snapshots \(s_1,\ldots,s_m\), shown in a \(4^3\) window; each sphere's colour and front-hemisphere white dot encode its direction relative to the learned principal axes \((\hat e_1,\hat e_2,\hat e_3)\) (key at top centre). The product \(q_{ab}=s_a s_b\) compares spins in snapshots \(a\) and \(b\); \(\hat e_1,\hat e_2,\hat e_{ab}\in S^3\) are learned unit vectors and \(w_{ab}>0\) are scalar weights.
 \textbf{b} Fitted maps for the four fields. Insets magnify the repellers (stars). The open diamond marks an attractor.
 \textbf{c} For \(m=2\), mean \(g(T)\) over five held-out bond samples on the cubic lattice at widths \(L_k=16,8,4\). The curves exchange order on heating across the microscopic repeller crossing (vertical dashed line and star, \(T=1.263\)).
 \textbf{d} Two snapshots \(s_1,s_2\) and the learned spherical field \(h\) on the square lattice, shown in a \(4\times4\) window. Both \textbf{a} and \textbf{d} show \(T=1.111\).
 \textbf{e} Fitted map for the square lattice. In \textbf{b} and \textbf{e}, solid curves span the training inputs and dashed lines mark the identity.
 \textbf{f} As in \textbf{c}, for five held-out bond samples on the square lattice. The curves retain their order throughout the scan.}
 \label{fig:glass_trajectory}
\end{figure}

In the three-dimensional Edwards--Anderson spin glass, competing interactions suppress bulk magnetisation on both sides of the transition. The replica overlap \(q_{12}(i)=s_1(i)s_2(i)\) records whether two equilibrium configurations of the same bond sample agree at site \(i\). In the glass phase this agreement is correlated over long distances\cite{edwards1975spin,ballesteros2000spin}. Taking the overlap field as given, Parisi et al.\ formulated an RG transformation for its probability measure\cite{parisi2001overlap}, and Bachtis used majority-rule blocking to estimate the critical point and exponents\cite{bachtis2024overlap}.

On the cubic lattice, a single snapshot maps onto antipodal points representing the local spin up to sign. With two snapshots drawn from one shuffled trajectory, the spherical encoder collapses onto an antipodal pair representing precisely the sitewise overlap (Fig.~\ref{fig:glass_trajectory}a). With three or four snapshots, the learned field on \(S^3\) spans combinations of pair overlaps while remaining invariant under simultaneous sitewise spin reversal.

The collapse of the two-snapshot field onto a single antipodal axis follows from the gauge symmetry of the bond distribution. At zero field, reversing both spins at one site together with all bonds incident on it leaves the equilibrium weight and the distant spins unchanged. For a symmetric bond distribution the two bond realisations are equally probable. After averaging over disorder, \((+,+)\) and \((-,-)\) therefore predict the same distribution of distant spin pairs, as do \((+,-)\) and \((-,+)\). In the disorder-averaged objective (Eq.~\eqref{eq:field}), gauge symmetry eliminates all linear-spin terms so that only the overlap component contributes, whose norm on \(S^{d-1}\) is uniquely maximised (with zero global mean) by an antipodal map; up to a global rotation on the sphere, an antipodal representation of \(q_{12}(i)\) is therefore the unique optimal two-snapshot field.

With one snapshot, the coordinate varies little and the fitted map has no repeller in the training range. With two, three or four snapshots, a repeller appears in each map (Fig.~\ref{fig:glass_trajectory}b). Pairing independent trajectories from the outset also recovers both the overlap and the repeller (Supplementary Section~\ref{sec:heldout_checks}).

For \(m=2\), each blocking step raises the mean \(g\) of the five held-out samples at low temperature and lowers it at high temperature (Fig.~\ref{fig:glass_trajectory}c). The measured drift reverses at \(T=1.139\) for \(16\cgrto8\) and \(1.263\) for \(8\cgrto4\). The fitted map captures this reversal but overestimates the low-temperature drift. The mean microscopic coordinate crosses the repeller at \(T=1.263\) for \(m=2\), \(1.316\) for \(m=3\) and \(1.385\) for \(m=4\), all above the bulk estimate \(T_c\simeq1.10\)\cite{janus2013critical}.

Blocking strengthens the correlation between \(g\) and the spin-glass susceptibility across samples, especially at low temperatures (Supplementary Section~\ref{sec:heldout_checks}).

\Needspace{4\baselineskip}
As a negative control, we repeated the two-snapshot analysis for the two-dimensional Edwards--Anderson model. On the square lattice with symmetric \(\pm J\) bonds and zero field, the system remains paramagnetic at all positive temperatures and becomes critical only at \(T=0\)\cite{parisentoldin2010glassy,fernandez2016twod}.

The two-snapshot encoder again collapsed onto the sitewise overlap (Fig.~\ref{fig:glass_trajectory}d). The fitted map lay above the identity throughout the training range, with no repeller (Fig.~\ref{fig:glass_trajectory}e). The three \(g(T)\) curves retained their order throughout the scan (Fig.~\ref{fig:glass_trajectory}f). Both blocking steps increased \(g\) at every temperature in all five held-out samples. The sign of \(g\) is arbitrary in each fit, but a reversal of the drift is independent of that choice.

\FloatBarrier

\subsection{Generalization across system parameters}
\label{sec:ising_scale_transfer}

\begin{figure}[!t]
 \centering
 \includegraphics[width=.99\linewidth]{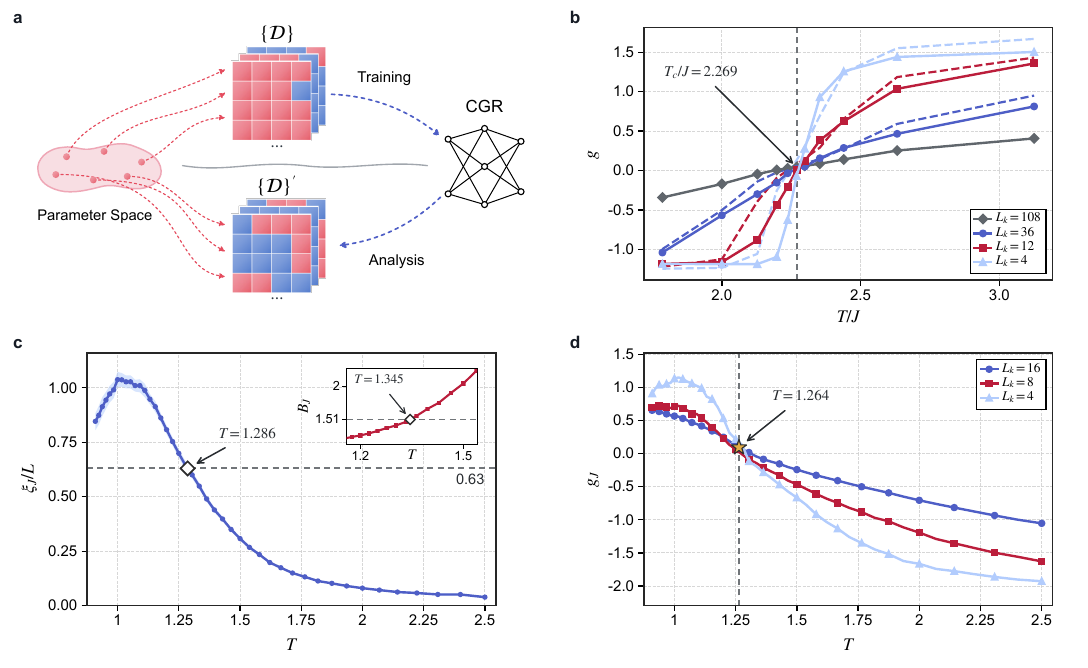}
 \caption{\textbf{Frozen flows on a larger Ising lattice and an unseen spin-glass sample.}
 \textbf{a} Training ensembles \(\{\mathcal D\}\) at \(L=36\) and independent test ensembles \(\{\mathcal D\}'\) at \(L=108\). Both stacks show \(4\times4\) windows from snapshots at \(K=0.38\).
 \textbf{b} Measured Ising coordinates (solid) and successive predictions from the microscopic coordinate (dashed). The vertical dashed line marks \(T_c\).
 \textbf{c} Overlap correlation length \(\xi_J/L\) for a new \(16^3\) bond sample. Shading gives the pointwise 95\% block-bootstrap interval. Diamonds mark the crossings of \(\xi_J/L=0.63\) and \(B_J=\langle q^4\rangle/\langle q^2\rangle^2=1.51\) (Binder ratio, inset), where \(q\) is the spatially averaged replica overlap.
 \textbf{d} Coordinates from a separate trajectory of the same sample, before and after each blocking step. The vertical dashed line and star mark the microscopic crossing of the frozen repeller (\(T=1.264\)).}
 \label{fig:ising_scale_transfer}
\end{figure}

\Needspace{3\baselineskip}
We first tested whether the CGR model fitted to the zero-field Ising data could predict the flow on a larger lattice. Training covered two blocking steps, \(36\cgrto12\cgrto4\) (Fig.~\ref{fig:ising_order}b). We froze the entire model and applied it to independent \(108\times108\) ensembles. Starting from each microscopic coordinate, we iterated \(R_b\) three times and compared the predictions with the coordinates measured after blocking to widths 36, 12 and 4 (Fig.~\ref{fig:ising_scale_transfer}a,b).

The four measured curves come closest near \(T_c\). Farther from the transition, the larger lattice shows the same trend, with \(g\) generally decreasing under blocking on the ordered side and increasing on the disordered side. The frozen flow reproduces this separation through the third step, with a more gradual rise at width 4 than observed.

For the three-dimensional spin glass, we tested generalisation across bond samples at fixed lattice size \(L=16\). We froze the CGR model fitted to eleven spin-glass samples and applied it to snapshots from a previously unseen realisation of the bonds \(\{J_{ij}\}\). The pseudocritical temperature varies across samples\cite{billoire2011pseudocritical}, and the fitted flow may capture only part of this variation. For the new sample, \(\xi_J/L\) crossed the preset threshold of 0.63 at \(T=1.286\) (95\% block-bootstrap interval \(1.275\)--\(1.296\)), and the Binder ratio reached 1.51 at \(T=1.345\) (Fig.~\ref{fig:ising_scale_transfer}c).

On independent trajectories of the same bond sample, \(g_J\) crossed the frozen repeller at \(T=1.264\) (four-chain range \(1.264\)--\(1.272\)), close to the correlation-length estimate (\(1.286\), 95\% interval \(1.275\)--\(1.296\)) and the five-sample crossing at \(1.263\) (Fig.~\ref{fig:ising_scale_transfer}d). The physical criteria agreed at 41 of 43 temperatures. All four chains gave \(g_J>g^*\) at 19 of the 20 glass-like temperatures (crossing \(g^*\) right near the highest glass-like point at \(T\approx1.27\)) and \(g_J<g^*\) at all 21 paramagnetic temperatures.

\subsection{Melting transition in experimental colloidal micrographs}
\label{sec:colloid_melting}

\begin{figure}[!t]
 \centering
 \includegraphics[width=.99\linewidth]{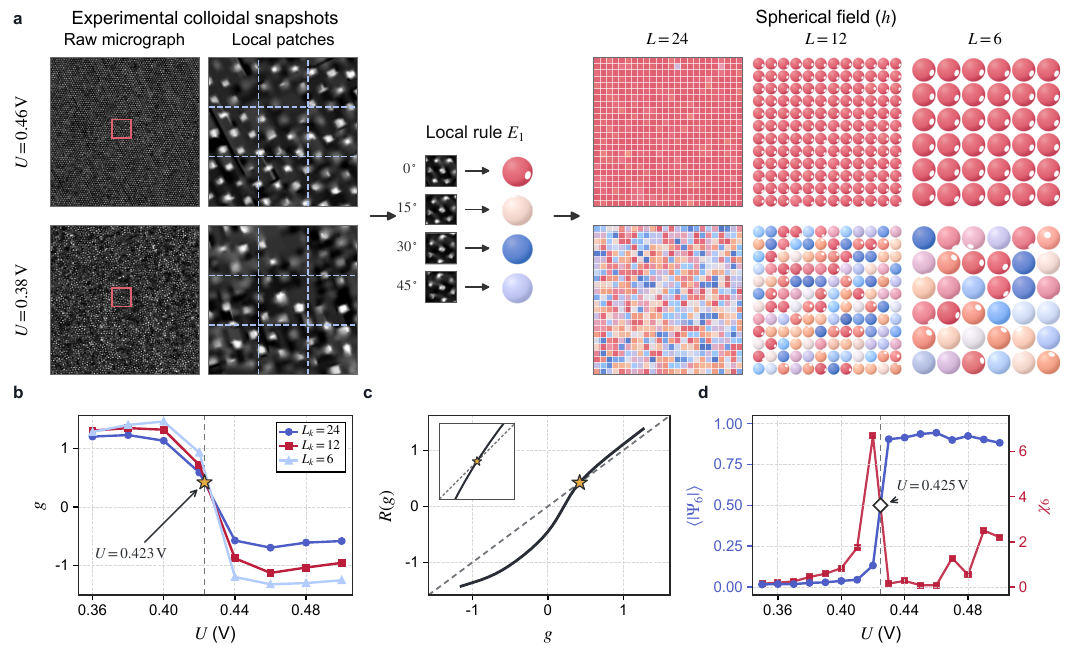}
 \caption{\textbf{Sixfold bond-orientational order and melting directly from raw experimental colloidal micrographs.}
 \textbf{a} Held-out raw video micrographs of a quasi-two-dimensional attractive colloidal monolayer at two magnetic-coil voltages (left; red box marks the central \(3\times3\)-cell crop), zoomed local patches showing the \(45\times45\)-pixel square windows (\(W\approx2.6\,a\), framing a full hexagonal neighbour shell) fed directly into the local encoder \(E_1\) without masking or particle tracking, the learned local rule \(E_1\) illustrated by four real rotated crystal patches (\(0^\circ\)--\(45^\circ\)) paired with the frame-averaged encoded orientation on the \(60^\circ\)-periodic circle of \(S^3\) (centre) and the resulting spherical field \(h\in S^3\) before and after two open-boundary blocking steps (right; coloured in the principal plane \((\hat e_1,\hat e_2)\) with spheres at coarser scales showing direction via colour and front-hemisphere white dot).
 \textbf{b} Coordinate of the eight held-out voltages at widths \(L_k=24,12,6\). The vertical dashed line and star mark the microscopic repeller crossing \(U^*=0.423\,\mathrm{V}\).
 \textbf{c} Fitted map \(R_2\) and identity (dashed). The inset magnifies the repeller (star).
 \textbf{d} Independent physical validation via the global Delaunay sixfold bond-orientational order parameter \(\langle|\Psi_6|\rangle=\langle|N^{-1}\sum_j\psi_6(j)|\rangle\) (blue, left axis) and \(4\times4\) sub-block orientational susceptibility \(\chi_6\) (red, right axis; peaking at \(0.42\,\mathrm{V}\)) across all sixteen voltages (computed from particle tracking solely for post-hoc evaluation). The vertical dashed line and diamond mark the half-height jump midpoint \(U_{\rm m}=0.425\,\mathrm{V}\) (\(\langle|\Psi_6|\rangle=0.5\)) across the first-order liquid--crystal melting step.}
 \label{fig:colloid_melting}
\end{figure}

To test whether CGR can detect collective order in noisy experimental particle systems without a lattice or particle tracking, we analysed raw video micrographs of a quasi-two-dimensional monolayer of superparamagnetic colloidal microspheres tuned by a 100-Hz in-plane rotating magnetic field. Raising the magnetic-coil voltage \(U\) from \(0.35\) to \(0.50\,\mathrm{V}\) (\(1.42\)--\(2.03\,\mathrm{mT}\)) strengthens the effective long-range isotropic dipolar attraction and drives a first-order melting transition between a disordered liquid and a hexagonally ordered crystal\cite{du2017melting} (Fig.~\ref{fig:colloid_melting}a). Because CGR assumes equilibrium ensembles that adequately sample symmetry-related sectors, whereas the macroscopic crystal orientation in a single recording remains kinetically locked over the observation time, we restore rotational ensemble sampling by applying an independent uniform random in-plane rotation to each extracted frame before centre-cropping to \(1{,}080\times1{,}080\) pixels (Supplementary Section~\ref{sec:data_generation}). Each cropped grayscale micrograph is tiled directly into a standard \(24\times24\) grid of \(45\times45\)-pixel square patches (\(W\approx2.6\) crystal lattice spacings, covering a particle and its full hexagonal neighbour shell). This procedure reflects only the physical isotropy of the monolayer, without prescribing any discrete rotational symmetry, masking, particle tracking, bond-network extraction, voltages or physical order parameters.

The same local encoder \(E_1\), connected spatial covariance objective and flow-fitting architecture used for all lattice models map each \(45\times45\)-pixel square patch onto \(h_i\in S^3\), followed by two open-boundary spherical blocking steps (\(24\cgrto12\cgrto6\), \(b=2\)). Without any rotational harmonic or symmetry prior, the learned angular response concentrates \(92.18\pm3.10\%\) of its harmonic power in the sixth (\(n=6\)) mode across five independent initialisations of \(E_1\) (with \(\le0.01\%\) fourfold \(n=4\) square-grid artefact in every seed, and \(97.10\%\) in the reference fit; Fig.~\ref{fig:colloid_melting}a), linearly explains the independently tracked complex Delaunay field \(\psi_6\) across ordered frames with \(R^2=0.922\pm0.003\) and spans a two-dimensional \(U(1)\) plane on \(S^3\) (rotated singular values \(1.000,\,0.606\pm0.120,\,0.023,\,0.013\)). The resulting field is spatially uniform across ordered domains at \(U=0.46\,\mathrm{V}\) and fluctuates rapidly in the liquid at \(U=0.38\,\mathrm{V}\). On the eight held-out voltages, the coordinate \(g\) closely tracks \(\langle|\psi_6|\rangle\), with absolute Spearman rank correlations of \(0.95\), \(0.90\) and \(0.88\) at grid widths 24, 12 and 6 in the reference fit (\(0.97\pm0.01\), \(0.92\pm0.03\) and \(0.91\pm0.05\) across five independent seeds; Supplementary Section~\ref{sec:heldout_checks}).

\FloatBarrier

Coarse-graining drives liquid and ordered colloidal configurations in opposite directions across a single repeller (Fig.~\ref{fig:colloid_melting}b,c). In the reference fit, the microscopic coordinate crosses \(g^*\) at \(U^*=0.423\,\mathrm{V}\) (and at \(0.424\) and \(0.425\,\mathrm{V}\) at widths 12 and 6), closely matching the measured transition drift reversals at \(0.426\,\mathrm{V}\) (\(24\cgrto12\)) and \(0.428\,\mathrm{V}\) (\(12\cgrto6\)). Across all five independent seeds (retraining both \(E_1\) and the flow model), every fit recovers an in-range repeller and improves substantially on the identity map at all three intervals (two-step error ratio \(0.223\pm0.089\), normalised RMSE \(0.098\pm0.033\)), placing the microscopic crossing at \(U^*=0.430\pm0.005\,\mathrm{V}\) and the coarser crossings at \(0.429\pm0.004\,\mathrm{V}\) and \(0.428\pm0.003\,\mathrm{V}\) (Supplementary Table~\ref{tab:flow_performance}). This estimate matches the independent physical melting transition located directly from tracked particles: between \(0.42\) and \(0.43\,\mathrm{V}\), the global sixfold bond-orientational order parameter \(\langle|\Psi_6|\rangle\) jumps sharply from \(0.13\) to \(0.91\) (crossing its half-height midpoint at \(U_{\rm m}=0.425\,\mathrm{V}\); Fig.~\ref{fig:colloid_melting}d), accompanied by a jump in local \(\langle|\psi_6|\rangle\) from \(0.66\) to \(0.92\) and a sharp peak in the sub-block orientational susceptibility \(\chi_6\) at \(0.42\,\mathrm{V}\) (Supplementary Section~\ref{sec:data_generation}). As a negative control, restricting training and evaluation to the pure-liquid sub-range (\(0.35\)--\(0.41\,\mathrm{V}\), which still spans a \(\sim20\%\) particle-density drift) yields \(0/5\) repellers and no sixfold mode (\(n=6\) power \(2.81\pm1.43\%\); Supplementary Table~\ref{tab:flow_performance}). Varying the patch width from \(1.7\,a\) to \(5.1\,a\) confirms robustness of the sixfold field recovery and transition location across tiling scales (Supplementary Section~\ref{sec:colloid_patch_ablation}). Consistent with real-space RG theory for first-order transitions\cite{nienhuis1975firstorder,fisher1982firstorder}, coarse-graining drives the ordered and disordered phases toward distinct pure-phase attractors separated by an unstable discontinuity fixed point; while this repeller accurately locates the melting boundary, distinguishing a first-order discontinuity fixed point (\(y_t=d_{\rm s}\)) from a continuous critical point (\(y_t<d_{\rm s}\)) requires cross-size scaling calibration beyond a single scalar flow.

\section{Discussion}

Our results show that a single physical criterion---maximising within-preparation connected spatial covariance across distant sites---suffices to uncover the physically relevant local fields of distinct many-body systems without control-parameter or order-parameter labels. When single-spin and multi-snapshot representations compete on equal footing, CGR selects linear spin order in the Ising ferromagnet (including at \(m=2\), where linear combinations dominate over replica overlap) while collapsing onto the gauge-invariant replica overlap \(q_{12}\) in the three-dimensional Edwards--Anderson spin glass. Embedding local fields on the unit sphere \(S^3\) and coarse-graining via parameter-free spherical block averaging unifies discrete \(\mathbb Z_2\) majority voting and continuous \(O(2)\) circular averaging within one architecture, preserving long-range orientational correlations in the planar XY magnet and spontaneously isolating sixfold bond-orientational order directly from noisy raw micrographs of an attractive colloidal monolayer. Across these systems, unstable repelling fixed points separate pure-phase attractors to locate phase boundaries for both continuous transitions and first-order melting\cite{nienhuis1975firstorder,fisher1982firstorder}, while reliably returning zero repellers in single-phase controls such as the two-dimensional spin glass and the pure-liquid colloidal regime.

More broadly, CGR exemplifies a structured division of labour between statistical physics and machine learning. Rather than approximating RG transformations inside a preselected coupling space or training a black-box phase classifier, the framework preserves the logical structure of a real-space RG calculation---local field identification, real-space coarse-graining and scale-flow stability analysis---while delegating only the choice of local field and ensemble coordinate to unsupervised learning. Because the resulting flow operates on local field statistics rather than lattice-specific parameters, frozen models transfer directly across system sizes in the Ising ferromagnet and across quenched disorder realisations in the three-dimensional spin glass. Where parts of the physical description are already known, any learned stage can be replaced directly by an analytical prescription.

Important quantitative and structural boundaries remain. Because \(Q\) tracks unit-normalised local observables on shrinking lattices rather than mapping back to bare Hamiltonian couplings, finite-range sampling limits asymptotic precision and linearised flow multipliers reflect observable-space rescaling rather than bare critical exponents (Supplementary Section~\ref{sec:heldout_checks}). Likewise, because repellers mark phase boundaries across both continuous critical points (\(y_t<d_{\rm s}\)) and first-order discontinuity fixed points (\(y_t=d_{\rm s}\)), determining bare thermal eigenvalues or transition order requires cross-size scaling calibration beyond a single scalar flow. Furthermore, an accurate one-dimensional flow with a repeller does not by itself guarantee a thermodynamic singularity: explicit symmetry-breaking perturbations can generate repelling directions even in an analytic phase through central-limit amplification of the block signal-to-noise ratio (up to a blocking-rule-dependent prefactor). Pairing flow stability with preparation-wise mean fields, the scale dependence of connected spatial correlations and multidimensional fixed-point stability separates collective ordering from explicit-bias amplification (Supplementary Section~\ref{sec:explicit_field_controls}). Finally, the site-wise, positive-covariance instantiation presented here targets spatially uniform (\(q=0\)) local orders in \(S^{d-1}\) (and single-shell image patches probe orientational rather than long-range translational order in the colloidal monolayer); extending CGR to staggered, frustrated or spatially modulated (\(q\neq0\)) orders is straightforward in principle by feeding multi-site unit-cell blocks into \(E_m\), whereas non-local topological order lies beyond local-field encodings.

A central motivation for combining machine learning with RG theory is to understand how collective order emerges in active matter, biological swarms and complex interacting particle systems where repeated observations precede a microscopic theory. Our colloidal monolayer experiment takes a direct step in this direction: even under experimental imaging noise and finite open-boundary fields of view, long-range connected covariance isolates the relevant orientational field and its melting boundary directly from raw micrographs without specifying the underlying symmetry beforehand. Extending this principle from purely spatial to spatio-temporal connected covariances could identify which local arrangements herald phase separation in active suspensions or which velocity fluctuations remain correlated across a biological swarm, suggesting both what to measure experimentally and where to begin building a collective theory.

\section{Methods}

For the registered snapshots \(\mathcal D\) of one preparation, we compare two paths to the same resolution (Fig.~\ref{fig:framework}b).
\begin{equation}
\begin{array}{@{}ccccccccc@{}}
 && g^{(0)} & \overset{R_b}{\cgrdashto} & g^{(1)} &
 \overset{R_b}{\cgrdashto} & g^{(2)} & \overset{R_b}{\cgrdashto} & \cdots \\[2pt]
 && \cgrup\scriptstyle Q && \cgrup\scriptstyle Q && \cgrup\scriptstyle Q \\[2pt]
 \mathcal D & \overset{E_m}{\cgrlongto} &
 \mathcal H^{(0)} & \overset{C_b}{\cgrlongto} & \mathcal H^{(1)} &
 \overset{C_b}{\cgrlongto} & \mathcal H^{(2)} & \overset{C_b}{\cgrlongto} & \cdots
\end{array}
\label{eq:closure}
\end{equation}
On the lower path, we block the maps with \(C_b\) and measure the coordinate with \(Q\). On the upper path, \(R_b\) predicts the same quantity one or two steps ahead. Supplementary Table~\ref{tab:nomenclature} lists the symbols.

\subsection{Local field extraction}

At a site \(i\) on a lattice or spatial grid, a site-wise multilayer perceptron \(E_m\) maps the local observations \((s_1(i),\ldots,s_m(i))\) from an ordered group of \(m\) snapshots onto the unit sphere \(S^{d-1}\) (\(d=4\), i.e.\ \(S^3\), for all experiments) by applying \(\ell_2\) normalisation to its output. We train \(E_m\) on the training ensembles to maximise the within-preparation connected spatial covariance across separations \(\mathcal S=\{1,2,4\}\) while penalising global directional bias,
\begin{equation}
 \mathcal L_E =
 -\frac{1}{|\mathcal S|}\sum_{r\in\mathcal S}
 \mathbb E_{\mathcal D}\!\left[\langle h_i\cdot h_{i+r\hat\delta}\rangle_{\mathcal D}
 -\|\boldsymbol\mu_{\mathcal D}\|_2^2\right]
 +\frac{1}{2}\|\boldsymbol\mu_{\rm global}\|_2^2,
 \label{eq:field}
\end{equation}
where \(h_i=E_m(s_1(i),\ldots,s_m(i))\in S^{d-1}\), \(\boldsymbol\mu_{\mathcal D}=\mathbb E_{\mathbf s\in\mathcal D}[\bar h(\mathbf s)]\) is the ensemble mean over \(m\)-snapshot groups \(\mathbf s=(s_1,\ldots,s_m)\) within a single preparation \(\mathcal D\), \(\boldsymbol\mu_{\rm global}=\mathbb E_{\mathcal D}[\boldsymbol\mu_{\mathcal D}]\) is the grand mean across training preparations, and the spatial inner product averages over sites, positive coordinate directions \(\hat\delta\) and sampled groups (using periodic shifts for lattice systems and interior pairs for open boundaries). In each update we draw \(\nu=4\) disjoint \(m\)-snapshot groups (\(4m\) distinct snapshots in total) per sampled preparation and estimate \(\|\boldsymbol\mu_{\mathcal D}\|_2^2\) via the unbiased \(U\)-statistic \(\frac{1}{\nu(\nu-1)}\sum_{a\neq b}\bar h(\mathbf s_a)\cdot\bar h(\mathbf s_b)\). Subtracting \(\|\boldsymbol\mu_{\mathcal D}\|_2^2\) inside the spatial covariance ensures that any spatially uniform preparation-level descriptor (such as local energy density in multi-site patches or session-dependent illumination in micrographs) yields zero connected covariance, while preserving true symmetry-breaking fields including nonzero external fields (\(B\neq0\)) in the Ising model. Numerical control parameters (including temperature, coupling, magnetic field and coil voltage), individual bond values and order-parameter labels were withheld throughout fitting.

All systems share the exact same two-hidden-layer, 32-unit SiLU encoder architecture for \(E_m\). For discrete lattice variables and continuous planar spins, \(E_m\) takes the concatenated site features across the \(m\) snapshots directly: signed spins in \(\{-1,+1\}^m\) for Ising and spin glasses, and unit spin vectors \((\cos\theta_j(i),\sin\theta_j(i))\) for XY. For the off-lattice colloidal monolayer, each \(1{,}080\times1{,}080\)-pixel grayscale micrograph (Supplementary Section~\ref{sec:data_generation}) is partitioned into a standard \(24\times24\) grid of \(45\times45\)-pixel square patches (\(W\approx2.6\,a\)); the \(2{,}025\) flattened pixel intensities of each square window feed directly into \(E_1\) without masking, particle tracking or bond-vector extraction (Supplementary Section~\ref{sec:training_config}).

After training \(E_m\), we freeze its parameters and divide the shuffled snapshots of each trajectory into disjoint ordered groups. Each group gives one spherical field map \(h^{(0)}\) at the original resolution. Together these maps form \(\mathcal H^{(0)}\).

\subsection{Real-space blocking}

We partition each spherical field map into disjoint blocks of side \(b\). The parameter-free blocking operator \(C_b\) replaces each block \(B\) by its normalised spherical mean,
\begin{equation}
 \bigl(C_b h\bigr)_B = \frac{\bar h_B}{\|\bar h_B\|_2},
 \qquad \bar h_B = \frac{1}{|B|}\sum_{i\in B} h_i.
 \label{eq:spherical_block}
\end{equation}
If \(\|\bar h_B\|_2\) vanishes numerically (exact cancellation), we substitute the value at the block origin. This single rule reduces identically to majority voting when \(h_i\) lies on an antipodal pair \(S^0\subset S^{d-1}\) and to the circular mean when \(h_i\) lies on an equator \(S^1\subset S^{d-1}\). Applying \(C_b\) to each map reduces its width from \(L\) to \(L/b^k\) in \(k\) steps.

\subsection{Ensemble encoding}

Local soft-alignment pattern frequencies give \(Q\) a fixed number of inputs at every resolution. We randomly divide maps from one ensemble into equal halves \(A\) and \(B\) and keep this partition across scales. From the training fields at depth zero, we compute the canonical principal unit axis \(\hat e_1\in S^{d-1}\) as the leading eigenvector of the second-moment matrix \(\mathbb E[h h^\top]\). For each \(2^{d_{\rm s}}\)-site window \(\Omega=\{0,1\}^{d_{\rm s}}\) anchored at corner \(h_0=h_a^{(k)}(i)\) with remaining corners \(\{h_w\}_{w\in \Omega\setminus\{0\}}\), we define soft alignment probabilities
\begin{equation}
 p_0(i) = \tfrac12\bigl(1+h_0\cdot\hat e_1\bigr),
 \qquad
 p_w(i) = \tfrac12\bigl(1+h_0\cdot h_w\bigr),
 \label{eq:soft_bits}
\end{equation}
and form the product distribution over binary patterns \(\alpha=(\alpha_0,\{\alpha_w\})\in\{0,1\}^{2^{d_{\rm s}}}\) averaged over all windows and maps in half \(P\),
\begin{equation}
 p^P_{k,\alpha}=\frac{1}{|P|\,|\Lambda_k|}
 \sum_{a\in P}\sum_{i\in\Lambda_k}
 \prod_{u\in \Omega}\bigl[\alpha_u\,p_u(i)+(1-\alpha_u)(1-p_u(i))\bigr].
 \label{eq:motif_frequency}
\end{equation}
Here \(a\) indexes maps on the lattice \(\Lambda_k\) in \(d_{\rm s}\) dimensions (sliding one site at a time, with periodic wrap for lattice systems and interior windows for open boundaries). This yields 16 pattern frequencies in all two-dimensional systems (including the open-boundary colloidal monolayer) and 256 in three dimensions, reducing bijectively to exact binary window counts whenever \(h_i\in\{\pm\hat e_1\}\) while preserving explicit symmetry breaking such as \(B\neq0\) in the Ising model.

To isolate features shared by the two halves, we train a variational autoencoder to predict each half from the other\cite{kingma2014autoencoding}. At every scale we standardise inputs using the means and standard deviations of pattern frequencies in the training ensembles at depth zero. A multilayer perceptron maps the frequencies in \(P\) to a diagonal Gaussian posterior \(q_P^{(k)}\) with mean \(\mu_P^{(k)}\). From one posterior draw \(\tilde g\), the decoder \(D_\psi\) predicts the unstandardised frequencies in \(\bar P\). The loss and coordinate are
\begin{equation}
 \mathcal L_Q=\mathbb E\!\left[
 \CE\!\left(p_k^{\bar P},D_\psi(\tilde g)\right)
 +\beta_Q(\tau)\,\KL\!\left(q_P^{(k)}\Vert \mathcal N(0,I)\right)\right],
 \qquad g^{(k)}=\tfrac12\left(\mu_A^{(k)}+\mu_B^{(k)}\right).
 \label{eq:encoder_total}
\end{equation}
Here \(\CE\) is the cross-entropy and \(\KL\) the Kullback--Leibler divergence from the posterior to a standard normal prior, weighted by \(\beta_Q(\tau)\) at update \(\tau\). We average over ensembles, partitions and posterior draws, weighting both directions and all scales equally. The networks are shared across scales. Only posterior means enter \(g^{(k)}\).

\subsection{Learning and testing the scale map}

One blocking step increases the logarithmic length scale \(\ell\) by \(\log b\). A multilayer perceptron represents the velocity \(V\) in a neural ordinary differential equation shared across preparations and resolutions\cite{chen2018node}. Its one-step map is
\begin{equation}
 \frac{\mathrm d g}{\mathrm d\ell}=V(g),\qquad R_b\bigl(g(0)\bigr)=g(\log b).
 \label{eq:ode}
\end{equation}
For \(S\) blocking steps we predict each measured coordinate from every finer resolution. We give all target scales equal weight and average over the starting points for each target.
\begin{equation}
 \mathcal L_R =
 \frac{10}{S}\sum_{k=1}^{S}\frac{1}{k}\sum_{k'=0}^{k-1}
 \mathbb E\left\|
 R_b^{\,k-k'}\bigl(\sg(g^{(k')})\bigr)-\sg(g^{(k)})
 \right\|_2^2 .
 \label{eq:allstart}
\end{equation}
Here \(R_b^{\,k-k'}\) denotes \((k-k')\)-fold iteration of \(R_b\), and we average over ensemble draws and partitions, keeping both endpoints paired. The stop-gradient operator \(\sg\) fixes both measurements while gradients pass through each application of \(R_b\). Equation~\eqref{eq:encoder_total} updates only \(Q\) and its decoder, and Eq.~\eqref{eq:allstart} updates only \(V\).

We compare the root mean square errors of \(R_b\) and the identity map on independent trajectories or, for the glass, unseen bond realisations. Supplementary Table~\ref{tab:flow_performance} reports their ratio for each blocking step and for the two-step prediction. In one dimension, fixed points of the autonomous flow are zeros of \(V\). We refine roots bracketed by sign changes of \(R_b(g)-g\) or \(V(g)\). A root \(g^*\) is repelling if \(R_b'(g^*)>1\). At evaluation, we locate the crossing of the mean held-out coordinate with \(g^*\) by linear interpolation in \(K=J/T\) for zero-field Ising, in coil voltage \(U\) for the colloidal monolayer and in temperature otherwise. We compare the resulting crossings with independent physical estimates where available. As a check that does not use the fitted map, we locate any sign changes of the measured drift \(\langle g^{(k+1)}-g^{(k)}\rangle\) (Supplementary Section~\ref{sec:heldout_checks}).

\Needspace{7\baselineskip}
\section*{Data Availability}

All lattice datasets used in this study were generated by numerical simulation, and the colloidal micrographs were acquired from experimental video microscopy of a quasi-two-dimensional attractive monolayer. Supplementary Sections~\ref{sec:data_generation} and~\ref{sec:training_config} describe the simulations, experimental data processing, data splits and snapshot grouping. Raw colloidal microscopy videos and the tracked particle coordinates used for post-hoc validation are available from the corresponding author upon reasonable request.

\section*{Acknowledgments}

We thank Zi Cai for technical guidance throughout this work.

\section*{Funding Statement}

This work was supported in part by NSFC (62625606) and the Fundamental and Interdisciplinary Disciplines Breakthrough Plan of the Ministry of Education of China (grant no.~JYB2025XDXM411).

\section*{Author Contributions}

R.W. conceived CGR, developed the code, designed and conducted the computational experiments, analysed the results and drafted the manuscript. Y.C. and X.C. designed and conducted the colloidal monolayer microscopy experiments and contributed to the physical analysis of the experimental data. J.Y. initiated and supervised the research and helped revise the manuscript.

\section*{Competing Interests}

The authors declare no competing interests.

\clearpage
\supplementarytitle{Supplementary Information}
\setcounter{subsection}{0}
\setcounter{equation}{0}
\setcounter{figure}{0}
\renewcommand{\thefigure}{S\arabic{figure}}
\renewcommand{\theHfigure}{supp.\arabic{figure}}
\renewcommand{\theequation}{S\arabic{equation}}
\renewcommand{\theHequation}{supp.\arabic{equation}}
\renewcommand{\thesubsection}{S\arabic{subsection}}
\renewcommand{\theHsubsection}{supp.\arabic{subsection}}
\renewcommand{\thesubsubsection}{S\arabic{subsubsection}}
\renewcommand{\theHsubsubsection}{supp.\arabic{subsubsection}}

\subsection{Nomenclature}

\begingroup
\setlength{\intextsep}{2pt}
\begin{table}[H]
 \centering
 \captionsetup{name=Supplementary Table,position=top,labelsep=period}
 \caption{A guide to the notation in the text and figures.}
 \label{tab:nomenclature}
 \small
 \setlength{\tabcolsep}{4pt}
 \setlength{\aboverulesep}{1.6pt}
 \setlength{\belowrulesep}{1.8pt}
 \renewcommand{\arraystretch}{1.07}
 \begin{tabularx}{\linewidth}{@{}p{.16\linewidth} p{.115\linewidth} >{\raggedright\arraybackslash}X@{}}
 \toprule
 \textbf{Context} & \textbf{Symbol} & \textbf{Definition}\\
 \midrule
 \textit{Snapshots} & \(\mathcal D_p\) & Ensemble of snapshots from a single preparation indexed by \(p\)\\
  & \(m\) & Number of snapshots per ordered group\\
  & \(s_j\) & Snapshot at position \(j\) in a group (local value \(s_j(i)\) at site \(i\))\\
 \midrule[.28pt]
 \textit{Local field} & \(E_m\) & Encoder mapping \(m\) observations at one site to a unit vector on \(S^{d-1}\)\\
  & \(h\) & Local spherical field (\(h_i\in S^3\))\\
  & \(\hat e_1,\hat e_2,\hat e_3\) & Orthonormal principal unit axes of the training fields on \(S^{d-1}\)\\
  & \(\nu\) & Disjoint \(m\)-snapshot groups drawn per preparation in Eq.~\eqref{eq:field} (\(\nu=4\), i.e.\ \(4m\) snapshots)\\
 \midrule[.28pt]
 \textit{Blocking} & \(b\) & Linear size of a block in lattice units\\
  & \(C_b\) & Blocking rule applied to each field map\\
  & \(k\) & Blocking depth, with \(k=0\) before the first step\\
  & \(L,\,L_k\) & Lattice width, reduced to \(L_k=L/b^k\) after \(k\) steps\\
  & \(\mathcal H^{(k)}\) & Ensemble of field maps after \(k\) blocking steps\\
 \midrule[.28pt]
 \textit{Scale flow} & \(Q\) & Ensemble encoder shared across resolutions\\
  & \(g\) & Ensemble coordinate measured at each scale by \(Q\)\\
  & \(d_g\) & Dimension of the ensemble coordinate\\
  & \(R_b\) & Learned one-step coordinate map, labelled \(R\) in plots\\
  & \(g^*\) & Fixed point of the fitted map, \(R_b(g^*)=g^*\)\\
 \midrule[.28pt]
 \textit{Control} & \(T\) & Preparation temperature\\
  & \(T_c\) & Transition temperature in the thermodynamic limit\\
  & \(U,\,U^*,\,U_{\rm m}\) & Coil voltage, CGR repeller crossing and \(\langle|\Psi_6|\rangle=0.5\) melting midpoint (colloids)\\
 \midrule[.28pt]
 \textit{Statistics} & \(r\) & Separation between two sites in lattice units\\
  & \(r_{\rm S}\) & Spearman rank correlation coefficient\\
 \midrule[.28pt]
 \textit{Ising model} & \(s(i)\) & Spin at site \(i\) in the Ising model or spin glass\\
  & \(J\) & Ferromagnetic exchange energy between neighbouring spins\\
  & \(K\) & Dimensionless coupling \(J/T\) in units with \(k_{\rm B}=1\)\\
  & \(K_c\) & Critical coupling at zero field\\
  & \(B\) & Dimensionless magnetic field\\
  & \(M\) & Signed magnetisation per site, \(N^{-1}\sum_i s(i)\) for \(N\) spins\\
  & \(g^\theta\) & Projection of \(g-g^*\) along the axis at angle \(\theta\) in Fig.~\ref{fig:ising_order}e\\
 \midrule[.28pt]
 \textit{Spin glass} & \(J\) & Realisation of the quenched bonds for one sample\\
  & \(q_{ab}(i)\) & Local overlap \(s_a(i)s_b(i)\) of replicas \(a\) and \(b\) with the same bonds\\
  & \(G_h(r)\) & Spatial correlation of the overlap field at separation \(r\)\\
  & \(\chi_{\rm SG}\) & Spin-glass susceptibility\\
 \midrule[.28pt]
 \textit{Colloids} & \(W\) & Width of square local image patch (\(45\times45\,\mathrm{px}\)) in colloidal micrographs\\
  & \(n\) & Angular harmonic order of the learned local encoder (\(n=6\) sixfold)\\
  & \(\psi_6,\,\Psi_6\) & Local and global sixfold bond-orientational order parameters (Delaunay, post-hoc validation)\\
 \bottomrule
 \end{tabularx}
\end{table}
\endgroup

\clearpage
\setcounter{subsubsection}{\value{subsection}}
\supplementarygroup{Supplementary Results}
\subsubsection{XY orientational correlations}
\label{sec:xy_orientation}

\begin{figure}[H]
 \centering
 \includegraphics[width=.93\linewidth]{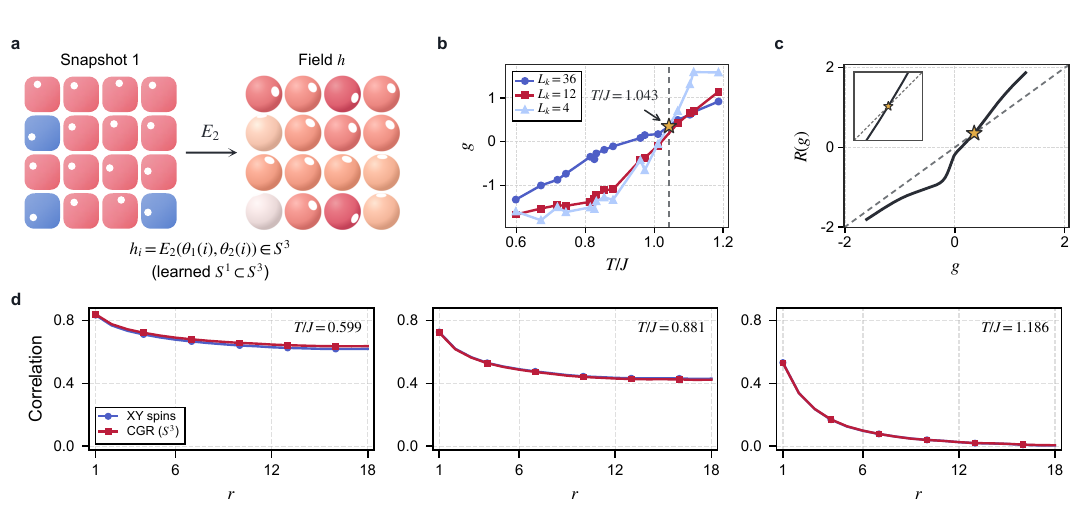}
 \caption{\textbf{Unified spherical CGR preserves planar XY orientational correlations and recovers a scale-flow repeller.}
 \textbf{a} Planar XY snapshot (\(\theta_1(i)\), left) and the learned spherical field \(h_i\in S^3\) (right, learned \(S^1\subset S^3\) embedding rendered as spheres whose colour and front-hemisphere white dot follow the continuous angle) from a held-out snapshot pair at \(T/J=0.815\). White dots on the left tiles indicate planar spin angles.
 \textbf{b} Mean coordinate at three resolutions on held-out trajectories. The vertical dashed line and star mark the microscopic repeller crossing (\(T/J=1.043\)).
 \textbf{c} Fitted map \(R_3\) and identity (dashed). The inset magnifies the repeller (star).
 \textbf{d} Spin correlations \(\langle\cos(\theta_i-\theta_j)\rangle\) (blue) and spherical CGR correlations \(\langle h_i\cdot h_j\rangle\) (red) at separation \(r\) across three temperatures.}
 \label{fig:xy_order}
\end{figure}

In the planar XY magnet, orientational correlations decay algebraically at low temperature despite the absence of spontaneous magnetisation. Vortex unbinding destroys this quasi-long-range order at the Berezinskii--Kosterlitz--Thouless (BKT) transition, \(T/J\simeq0.893\)\cite{hasenbusch2005xy,pelissetto2013bkt}. Testing CGR on planar spins evaluates whether the same unit-sphere architecture handles continuous \(O(2)\) symmetry without a separate angular branch.

Given paired XY snapshots, the spherical encoder selects one snapshot from each pair and learns an isometric circle \(S^1\subset S^3\) directly from the sitewise spin vectors (Fig.~\ref{fig:xy_order}a). Across all temperatures---low temperature, near the BKT transition (\(T/J=0.881\)) and high temperature---the spherical field correlation \(\langle h_i\cdot h_j\rangle\) remains virtually indistinguishable from the exact XY spin correlation \(\langle\cos(\theta_i-\theta_j)\rangle\) far beyond the four-site training range (Fig.~\ref{fig:xy_order}d).

Under parameter-free spherical block averaging, the learned flow improves on the identity map on average at all three intervals across five independent seeds (and in every fit on both the first-step and two-step intervals), with a two-step error ratio of \(0.427\pm0.075\) (Supplementary Table~\ref{tab:flow_performance}). Every fit recovers an in-range repeller (5/5), with microscopic crossings above the bulk transition at \(T/J=1.034\pm0.020\) (Fig.~\ref{fig:xy_order}b,c).

\FloatBarrier
\subsubsection{Colloidal patch-size robustness}
\label{sec:colloid_patch_ablation}

\begin{figure}[!t]
 \centering
 \includegraphics[width=.92\linewidth]{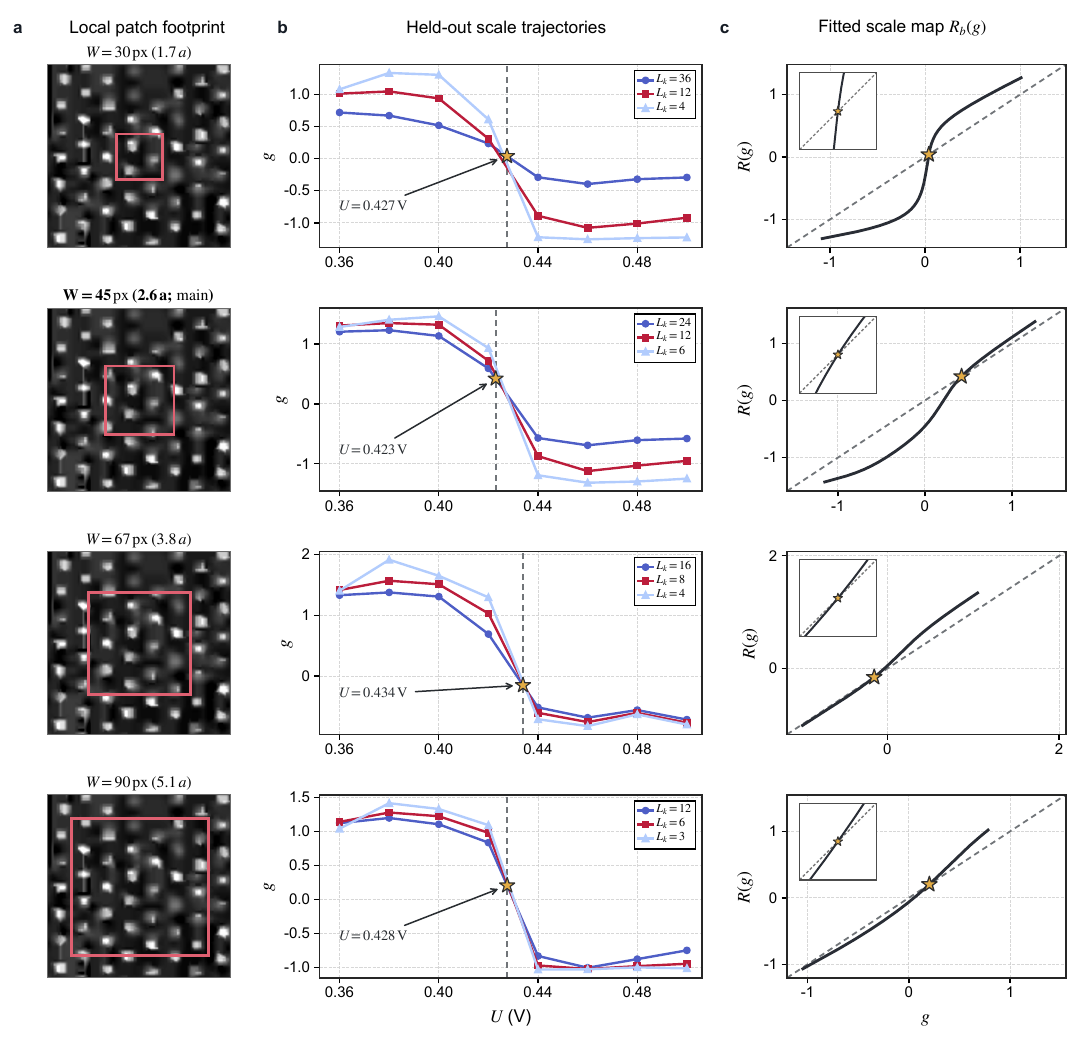}
 \caption{\textbf{Robustness of sixfold orientational field recovery and transition location across square patch widths in experimental colloidal micrographs.}
 \textbf{a} Footprint of one disjoint square patch \(W\times W\) (red box) overlaid on the same \(120\times120\)-pixel crystal field of view (\(U=0.46\,\mathrm{V}\)) for \(W=30, 45, 67\) and \(90\,\mathrm{px}\) (\(1.7\,a, 2.6\,a, 3.8\,a\) and \(5.1\,a\); nearest-neighbour spacing \(a\approx17.5\,\mathrm{px}\)).
 \textbf{b} Held-out coordinates \(g(U)\) across the three blocking scales for the reference seed (91), with vertical dashed lines and stars marking the microscopic repeller crossings \(U^*\).
 \textbf{c} Corresponding fitted scale maps \(R_b(g)\) and identity (dashed), with insets magnifying the repeller (star).}
 \label{fig:colloid_patch_ablation}
\end{figure}

To verify that field discovery and transition detection in raw colloidal micrographs do not depend on a fine-tuned tiling window, we repeated the reference single-seed fit (seed 91, evaluated separately from the five-seed benchmark in Supplementary Table~\ref{tab:flow_performance}) across four strictly disjoint square patch widths spanning from a partial nearest-neighbour shell to multiple hexagonal shells: \(W=30\,\mathrm{px}\) (\(1.7\,a\); \(36\cgrto12\cgrto4\), \(b=3\)), \(W=45\,\mathrm{px}\) (\(2.6\,a\); \(24\cgrto12\cgrto6\), \(b=2\), main text), \(W=67\,\mathrm{px}\) (\(3.8\,a\); \(16\cgrto8\cgrto4\), \(b=2\)) and \(W=90\,\mathrm{px}\) (\(5.1\,a\); \(12\cgrto6\cgrto3\), \(b=2\); Supplementary Fig.~\ref{fig:colloid_patch_ablation}). Across all four widths, the same local encoder \(E_1\) spontaneously locks onto the sixth angular harmonic (\(n=6\) power \(98.84\%\), \(97.10\%\), \(80.10\%\) and \(80.85\%\), with \(0.00\%\) fourfold \(n=4\) power throughout), linearly explains the independently tracked Delaunay field \(\psi_6\) on ordered frames with \(R^2=0.905\), \(0.922\), \(0.887\) and \(0.892\), and recovers an in-range repeller crossing at \(U^*=0.427\), \(0.423\), \(0.434\) and \(0.428\,\mathrm{V}\). Both \(W=30\,\mathrm{px}\) (\(1.7\,a\)) and \(W=45\,\mathrm{px}\) (\(2.6\,a\)) preserve a full two-dimensional \(U(1)\) representation on \(S^3\) (\(\mathrm{SV}_2/\mathrm{SV}_1=0.85\) and \(0.79\)) together with clear multi-scale flow separation. At larger multi-hexagon widths (\(3.8\,a\) and \(5.1\,a\)), each microscopic cell already pre-averages many particles, so the compact encoder \(E_1\) compresses toward a one-dimensional projection (\(\mathrm{SV}_2/\mathrm{SV}_1=0.04\) and \(0.16\), near the \(8/\pi^2\approx81.06\%\) fundamental harmonic share of a binary switch) and the subsequent coarse-graining displacement narrows toward the identity diagonal, leaving \(W\approx1.5\text{--}2.6\,a\) as the natural operating range for preserving scale-flow dynamic range.

\FloatBarrier
\clearpage
\subsubsection{Explicit symmetry-breaking fields and multidimensional stability}
\label{sec:explicit_field_controls}

\begin{figure}[H]
 \centering
 \includegraphics[width=.99\linewidth]{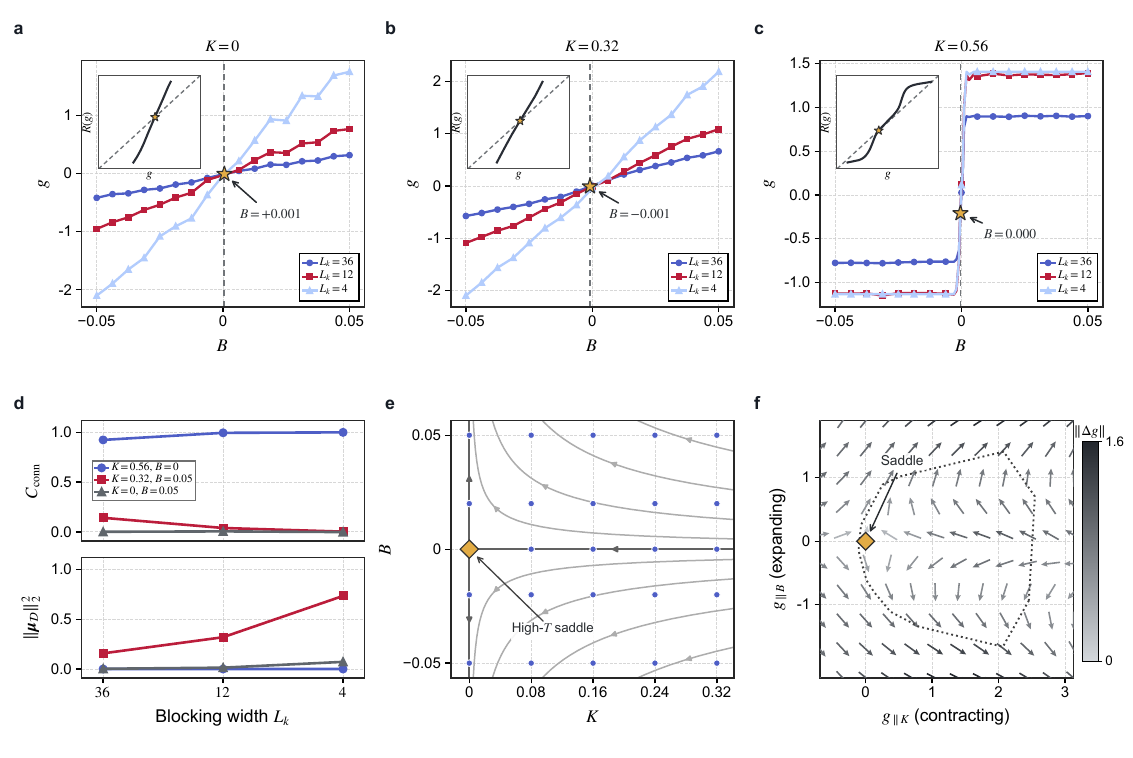}
 \caption{\textbf{Explicit symmetry-breaking controls, fixed-window comparison with a first-order coexistence scan, cross-scale diagnostics and high-temperature saddle-point topology.}
 \textbf{a} One-dimensional magnetic-field scan (\(B\in[-0.05,0.05]\)) of non-interacting spins (\(K=0\), reference seed 91) at widths \(L_k=36,12,4\) with fitted map \(R_3(g)\) (inset). Despite the absence of any thermodynamic phase transition, majority amplification of the explicit bias generates a one-dimensional repeller at \(B\simeq0\) (vertical dashed line and star) with smooth linear curves and an unsaturated map.
 \textbf{b} Same one-dimensional field scan in the high-temperature paramagnetic Ising phase (\(K=0.32<K_c\)), which likewise exhibits smooth linear response, an unsaturated map and a one-dimensional repeller at \(B\simeq0\).
 \textbf{c} Identical field scan in the ordered ferromagnetic Ising phase (\(K=0.56>K_c\)) crossing the true first-order coexistence line at \(B=0\): \(g(B)\) displays a sharp finite-size step separating two flat saturated plateaux (on which \(L_1=12\) and \(L_2=4\) collapse) and an S-shaped saturating \(R_3(g)\) (inset).
 \textbf{d} Window-independent cross-scale diagnostic across blocking widths \(L_k=36,12,4\) showing within-preparation connected spatial covariance \(C_{\mathrm{conn}}\) (top) and squared preparation mean \(\|\boldsymbol\mu_{\mathcal D}\|_2^2\) (bottom) for zero-field ordered Ising (\(K=0.56,\,B=0\)), high-temperature Ising (\(K=0.32,\,B=0.05\)) and independent spins (\(K=0,\,B=0.05\)).
 \textbf{e} Training sampling grid (blue points) and schematic high-temperature RG saddle flow (grey) in the purely paramagnetic parameter region \(K\in[0,0.32],\,B\in[-0.05,0.05]\), mirroring Fig.~\ref{fig:ising_order}d. Trajectories contract horizontally toward \(K=0\) and expand vertically away from \(B=0\) around the high-temperature saddle point (gold diamond).
 \textbf{f} Learned two-dimensional CGR flow (\(d_g=2\), seed 91) corresponding to \textbf{e}, rotated into coordinates aligned with the correlation perturbation (\(g_{\parallel K}\)) and the orthogonal magnetic perturbation (\(g_{\parallel B}\)) centred on the learned fixed point. In contrast to the two-dimensional critical repeller of Fig.~\ref{fig:ising_order}e, CGR recovers the high-temperature saddle point (gold diamond; \(\lambda_K=0.14<1\), \(\lambda_B=2.47>1\)).}
 \label{fig:explicit_field_diagnostics}
\end{figure}

Accurate scale-flow prediction together with a one-dimensional repelling fixed point does not by itself prove a thermodynamic phase transition. Consider non-interacting spins (\(K=0\)) in an external magnetic field \(B\), where \(m=\tanh B\) and the free energy is analytic everywhere. For antipodal encodings \(h_i=\pm s_i\hat e_1\), the \(3\times3\) spherical block mean \(C_3\) reduces to majority voting over \(N=b^{d_{\rm s}}=9\) spins and yields the exact one-dimensional map \(F(m)=2\Pr[\mathrm{Binomial}(9,(1+m)/2)\ge 5]-1\). This map has an unstable fixed point at \(m=0\) with exact linear multiplier
\begin{equation}
 \lambda_{\mathrm{maj}}
 = \frac{N\binom{N-1}{(N-1)/2}}{2^{N-1}}
 = \frac{630}{256}\approx 2.461 > 1,
 \label{eq:maj_multiplier}
\end{equation}
consistent with the central-limit scaling \(b^{d_{\rm s}/2}\) of the block signal-to-noise ratio up to a blocking-rule-dependent finite-block prefactor (giving \(y_{\mathrm{eff}}=\log\lambda_{\mathrm{maj}}/\log 3\approx 0.820\)). Consequently, scanning an explicit symmetry-breaking field across \(B=0\) drives trajectories toward \(m=\pm1\) on either side of \(B=0\) even without any interparticle interaction.

To test this effect directly with unmodified CGR (five seeds, 91--95; \(L=36\cgrto12\cgrto4\), \(b=3\), \(m=1\)), we ran two one-dimensional field-scan negative controls over \(B\in[-0.05,0.05]\) (9 training and 17 held-out fields): non-interacting spins (\(K=0\)) and the high-temperature paramagnetic Ising model (\(K=0.32<K_c\)), alongside a positive control on the identical training field grid (with extra near-zero held-out fields) deep in the ordered ferromagnetic phase (\(K=0.56>K_c\), crossing the first-order coexistence line at \(B=0\)). At \(K=0\), although within-preparation connected spatial covariance vanishes identically, the global-mean term in Eq.~\eqref{eq:field} still separates the binary inputs \(\{-1,+1\}\) into antipodal unit vectors in all five seeds. Both paramagnetic negative controls recover an in-range repeller near \(B=0\) in 5/5 seeds with strong two-step flow accuracy (\(0\to2\) error ratio \(0.207\pm0.027\) and normalised RMSE \(0.171\pm0.023\) at \(K=0\); \(0.109\pm0.031\) and \(0.070\pm0.021\) at \(K=0.32\); Supplementary Fig.~\ref{fig:explicit_field_diagnostics}a,b and Supplementary Table~\ref{tab:explicit_field_summary}). On this fixed small-field window, the ordered scan at \(K=0.56\) (5/5 repellers near \(B=0\), \(0\to2\) ratio \(0.342\pm0.096\), normalised RMSE \(0.124\pm0.025\)) looks strikingly different: because the finite-size coexistence width scales as \(\Delta B\sim(L^2 m_0)^{-1}\approx 10^{-3}\ll 0.05\), \(g(B)\) jumps sharply between two flat pure-phase plateaux on which \(L_1=12\) and \(L_2=4\) collapse, and \(R_3(g)\) bends into a saturating S-curve (Supplementary Fig.~\ref{fig:explicit_field_diagnostics}c), whereas \(K=0\) and \(K=0.32\) remain smooth linear ramps whose maps keep diverging across the entire scan range. However, because widening the external-field range (for example to \(|B|\sim 3\), where \(\tanh B\approx\pm1\)) would also drive non-interacting spins into flat plateaux and an S-shaped map, fixed-window curve shape alone is not a scan-range-invariant discriminant.

Removing the \(\mathbb Z_2\)-odd anchor channel \(p_0\) from Eq.~\eqref{eq:soft_bits} (retaining only the eight \(\mathbb Z_2\)-even relative-alignment frequencies) is neither desirable nor sufficient: it would blind Stage~2 to symmetry-breaking field perturbations such as Fig.~\ref{fig:ising_order}e--g, and while it removes the in-range repeller at \(K=0\) (0/5 seeds, \(0\to2\) ratio \(2.498\pm1.901\)), it still produces 5/5 repellers at \(K=0.32\) (\(0\to2\) ratio \(0.525\pm0.127\)). The reason is the exact decomposition of the disconnected two-point correlation,
\begin{equation}
 \langle h_i\cdot h_{i+r\hat\delta}\rangle_{\mathcal D}
 = C_{\mathrm{conn}}(r) + \|\boldsymbol\mu_{\mathcal D}\|_2^2.
 \label{eq:conn_decomp}
\end{equation}
At \(K=0.32\), blocking lowers the short-range connected correlation \(C_{\mathrm{conn}}\) near \(B=0\), whereas at larger \(|B|\) the amplified bias \(\|\boldsymbol\mu_{\mathcal D}\|_2^2\) dominates and increases the disconnected correlation, creating a false repeller even in the \(\mathbb Z_2\)-even sector.

Instead, keeping the full CGR architecture intact, two window-independent physical consistency checks clearly separate explicit-bias amplification from collective ordering (Supplementary Fig.~\ref{fig:explicit_field_diagnostics}d--f and Supplementary Table~\ref{tab:explicit_field_summary}). First, tracking \(C_{\mathrm{conn}}\) alongside \(\|\boldsymbol\mu_{\mathcal D}\|_2^2\) across scales reveals opposite behaviour: in the zero-field ordered Ising phase (\(K=0.56,\,B=0\)), \(\|\boldsymbol\mu_{\mathcal D}\|_2^2\approx0\) while \(C_{\mathrm{conn}}\) rises from \(0.924\) to \(0.995\) to \(1.000\) across \(L_k=36,12,4\); by contrast, at \(K=0,\,B=0.05\), \(C_{\mathrm{conn}}\) remains indistinguishable from zero at all scales (\(0.001,\,0.005,\,-0.002\)) while \(\|\boldsymbol\mu_{\mathcal D}\|_2^2\) grows (\(0.002\to0.014\to0.072\)), and at \(K=0.32,\,B=0.05\), \(C_{\mathrm{conn}}\) decays monotonically toward zero (\(0.142\to0.039\to0.003\)) while \(\|\boldsymbol\mu_{\mathcal D}\|_2^2\) surges (\(0.157\to0.319\to0.734\)). Because finite-size crossovers with \(\xi\gtrsim L\) (for instance in \(T_c=0\) models with rapidly growing correlation lengths) or non-interacting finite domains larger than the observation scale can still satisfy \(\boldsymbol\mu_{\mathcal D}=0\) with elevated \(C_{\mathrm{conn}}\) at fixed \(L\), this check serves specifically as a physical consistency diagnostic against explicit-bias artefacts rather than a universal sufficient proof of a thermodynamic singularity, which ultimately requires finite-size scaling as \(L\to\infty\).

Second, when both correlation and field perturbations are varied jointly in two dimensions, the high-temperature fixed point and the critical fixed point have distinct topological stability. Expanding \(3\times3\) majority voting around \(K=B=0\) in the two observables \((g_1,g_2)=(\langle s_i\rangle,\langle s_i s_j\rangle_c)\) gives \(\lambda_M=630/256\approx2.461>1\) along the magnetic axis and, because two adjacent \(3\times3\) blocks share three boundary edges with pivotal spin probability \(\binom{8}{4}/2^8=70/256\), a contracting multiplier \(\lambda_C=3(70/256)^2\approx0.224<1\) along the nearest-neighbour correlation axis: \(DR_3\simeq\mathrm{diag}(2.461,\,0.224)\), a saddle point. Training unmodified two-dimensional CGR (\(d_g=2\), five seeds) strictly within the paramagnetic grid \(K\in\{0,0.08,0.16,0.24,0.32\}\), \(B\in\{-0.05,-0.02,0,0.02,0.05\}\) yields 0/5 two-dimensional repellers inside the training hull and recovers a saddle point near \(K=B=0\) in 5/5 fits (\(0\to2\) error ratio \(0.241\pm0.059\), normalised RMSE \(0.237\pm0.062\)), with linearised multipliers \(\lambda_B=2.62\pm0.30>1\) along the magnetic perturbation and \(\lambda_K=0.15\pm0.06<1\) along the correlation perturbation (Supplementary Fig.~\ref{fig:explicit_field_diagnostics}e,f). This saddle topology contrasts directly with the two-dimensional Ising critical point in Fig.~\ref{fig:ising_order}e, where both directions expand (\(\lambda_B=1.42\pm0.09\), \(\lambda_K=4.24\pm0.88\); 5/5 repellers).

\begin{table}[H]
 \centering
 \captionsetup{name=Supplementary Table,position=top,labelsep=period}
 \caption{Explicit-field controls and two-dimensional fixed-point stability across five independent seeds (91--95, \(L=36\cgrto12\cgrto4\), \(b=3\)).}
 \label{tab:explicit_field_summary}
 \small
 \setlength{\tabcolsep}{3.0pt}
 \renewcommand{\arraystretch}{1.07}
 \begin{tabularx}{\linewidth}{@{}>{\raggedright\arraybackslash}Xccccc@{}}
 \toprule
 Regime and scan & \(d_g\) & Topology (5 seeds) & \(\lambda_B\) & \(\lambda_K\) & \(0\to2\) ratio \\
 \midrule
 Independent spins (\(K=0\), \(B\)-scan) & 1 & 5/5 1D repeller & --- & --- & \(0.207\pm0.027\) \\
 Independent spins (\(K=0\), no \(p_0\)) & 1 & 0/5 1D repeller & --- & --- & \(2.498\pm1.901\) \\
 High-\(T\) Ising (\(K=0.32\), \(B\)-scan) & 1 & 5/5 1D repeller & --- & --- & \(0.109\pm0.031\) \\
 High-\(T\) Ising (\(K=0.32\), no \(p_0\)) & 1 & 5/5 1D repeller & --- & --- & \(0.525\pm0.127\) \\
 Ordered Ising (\(K=0.56\), \(B\)-scan, 1st-order) & 1 & 5/5 1D repeller & --- & --- & \(0.342\pm0.096\) \\
 High-\(T\) paramagnetic (\(K\in[0,0.32],\,B\)) & 2 & 5/5 saddle (0/5 rep.) & \(2.62\pm0.30\) & \(0.15\pm0.06\) & \(0.241\pm0.059\) \\
 Analytic \(3\times3\) majority (\(K=B=0\)) & 2 & Saddle & \(2.461\) & \(0.224\) & --- \\
 Critical Ising (Fig.~\ref{fig:ising_order}e; \(K,B\)) & 2 & 5/5 2D repeller & \(1.42\pm0.09\) & \(4.24\pm0.88\) & \(0.264\pm0.053\) \\
 \bottomrule
 \end{tabularx}
\end{table}

\FloatBarrier
\Needspace{6\baselineskip}
\subsubsection{Robustness tests}
\label{sec:heldout_checks}

For all 15 settings in Supplementary Table~\ref{tab:flow_performance}, we repeated the reference fit (seed 91) with seeds 92--95, keeping the trajectories, data splits and blocking rule \(C_b\) fixed while independently retraining both the local spherical encoder \(E_m\) and the scale-flow model \((Q,V)\) for every seed. We tested whether each fit recovered a repeller and predicted the coordinate after blocking held-out configurations. We also tested field extraction and flow fitting on spin-glass snapshots paired across independent ladders, and on a pure-liquid colloidal negative control (\(0.35\)--\(0.41\,\mathrm{V}\)).

For the three-dimensional glass, we paired snapshots from independent ladders at fixed bonds and temperature throughout field extraction and fitting across all five seeds. Every independent encoder collapsed onto an empirically rank-1 antipodal representation of the sitewise overlap (singular values \(2.00, 0.00, 0.00, 0.00\) to two decimal places), and every fit recovered a repeller (\(5/5\)). On the five held-out samples in the reference fit, the drift reversed at \(T=1.175\) and \(1.295\) for \(16\cgrto8\) and \(8\cgrto4\), compared with \(1.139\) and \(1.263\) for within-ladder pairs. Resampling the five bond samples 2,000 times (preserving all temperatures and resolutions) gave 95\% confidence intervals for the cross- minus within-ladder shift of \([0.010,0.084]\) (1,814 paired resamples with a unique drift zero under both protocols) and \([-0.008,0.136]\) (1,543 resamples), respectively, while two-step predictive accuracy remained closely matched (\(0.553\pm0.048\) versus \(0.586\pm0.053\)).

At low temperature the overlap remained correlated across half the box for independent ladders with the same bonds. Mismatching the bonds gave \(|G_h(8)|<0.002\) at all three temperatures tested. At each temperature we ranked the five samples by \(g\) on one ladder and by the microscopic spin-glass susceptibility \(\chi_{\rm SG}\) on two others. Below \(T=1.10\), the mean Spearman coefficient \(r_{\rm S}\) rose from 0.77 to 0.89 to 0.94 as the width decreased from 16 to 8 to 4. Blocking may suppress local fluctuations while preserving long-range overlap correlations.

We compared \(g\) with observables measured directly from the configurations, aligning its sign across fits on training inputs at depths 0 and 1. In the zero-field Ising model, \(g\) tracked both absolute magnetisation (\(r_{\rm S}=-0.997\)) and nearest-neighbour spin correlation (\(r_{\rm S}=-0.999\)). In the experimental colloidal monolayer, the five independent encoders \(E_1\) concentrated \(92.18\pm3.10\%\) of their angular harmonic power in the \(n=6\) mode (with \(\le0.01\%\) fourfold \(n=4\) power in every seed), linearly explained the tracked complex Delaunay field \(\psi_6\) on ordered frames with \(R^2=0.922\pm0.003\), and spanned a two-dimensional plane on \(S^3\) (rotated singular values \(1.000,\,0.606\pm0.120,\,0.023,\,0.013\)); \(g\) tracked \(\langle|\psi_6|\rangle\) across the eight held-out voltages with mean absolute Spearman rank correlations of \(0.97\pm0.01\), \(0.92\pm0.03\) and \(0.91\pm0.05\) at grid widths 24, 12 and 6 across the five seeds (and \(0.95\), \(0.90\) and \(0.88\) held-out, or \(0.87\), \(0.84\) and \(0.82\) across all sixteen voltages, in the reference fit; Fig.~\ref{fig:colloid_melting}). In the XY model, the learned spherical field preserved long-distance spin correlations across all temperatures far beyond the four-site training range (Fig.~\ref{fig:xy_order}).

We counted a fit as recovering a repeller if it contained at least one in the range of training coordinates at depths 0 and 1. For scalar Ising, glass and colloidal fits we bracketed zeros of \(R_b(g)-g\). For XY we solved \(V(g)=0\) and checked \(|R_b(g)-g|<10^{-7}\). For the joint Ising scan, the search started from a \(21\times21\) grid inside the convex hull of the training coordinates, the training coordinates themselves and the zero-field means. We kept solutions inside the hull with \(\|V(g)\|_\infty<10^{-8}\) and \(\|R_b(g)-g\|_\infty<10^{-7}\), merging roots within \(10^{-6}\) in training-standardised coordinates. At a repeller both eigenvalue moduli of \(DR_b\) exceeded one by more than \(10^{-5}\). We associated each perturbation with the eigendirection closest to its displacement in the microscopic encoding. Varying \(K\) from 0.41 to 0.47 at zero field selected the direction with multiplier \(4.24\pm0.88\), while reversing \(B\) from \(-0.002\) to \(+0.002\) at \(K=0.44\) selected the direction with multiplier \(1.42\pm0.09\) (mean \(\pm\) s.d. across five fits, with distinct thermal and magnetic axes in 5/5 fits). Notably, the thermal multiplier exceeds the magnetic multiplier---the opposite ordering to the bare coupling-space RG eigenvalues \(b^{y_t}=3\) (\(y_t=1\)) and \(b^{y_h}=3^{15/8}\approx7.85\) (\(y_h=15/8\))---for a direct physical reason. Although any smooth invertible reparameterisation of \((K,B)\) preserves fixed-point eigenvalues, the scale-shared encoder \(Q\) acts on local plaquette observables of the unit-normalised block spins (dominated by the nearest-neighbour correlation \(\delta E^{(k)}\) and block magnetisation \(M^{(k)}\)), not on the bare couplings directly. Near criticality in \(d_{\rm s}=2\) dimensions, \(\delta E\) varies nearly linearly with \(K-K_c\) (up to a logarithmic correction), so one blocking step amplifies the thermal observable by \(\sim b^{y_t}=3\). By contrast, the block magnetisation obeys the singular power law \(M\sim\operatorname{sign}(B)\,|B|^{1/\delta}\) (\(\delta=15\)) on the critical isotherm---and likewise satisfies \(M(L/b,\,b^{y_h}B)/M(L,B)=b^{y_h-(2y_h-d_{\rm s})}=b^{d_{\rm s}-y_h}\) in the finite-size linear regime where \(M\propto L^{2y_h-d_{\rm s}}B\)---so unit-normalised blocking amplifies \(M^{(k)}\) by only the spin scaling factor \(b^{d_{\rm s}-y_h}=3^{1/8}\approx1.15\) per step (directly measured on the \(K=0.44,\,B=\pm0.002\) configurations as \(1.16\) for \(36\cgrto12\) and \(1.14\) for \(12\cgrto4\)), rather than \(b^{y_h}\approx7.85\). Recovering the bare coupling-space eigenvalues \(b^{y_t}\) and \(b^{y_h}\) requires matching blocked ensembles against unblocked reference simulations at the smaller width \(L/b\), as in Monte Carlo RG, together with finite-size scaling across lattice sizes. For scalar fits we located crossings by interpolating the mean held-out coordinate between adjacent scan values. We independently located changes in flow direction by interpolating the measured mean displacement through zero.

We compared \(R_b\) with the identity on the same held-out ensembles (Supplementary Table~\ref{tab:flow_performance}). Each of four seeds (91002--91005) split a trajectory's maps into halves shared across scales. For Ising and the colloidal monolayer we predicted from the split-averaged coordinate. For the glass we averaged predictions and targets over splits at fixed bonds and temperature. For XY we scored each split separately. We pooled squared errors across records and coordinate components.

Across training seeds, the microscopic zero-field Ising coordinate reached the repeller at \(K=0.423\pm0.014\) (tightening under coarse-graining to \(0.429\pm0.006\) at width 12 and \(0.432\pm0.002\) at width 4). When supplied paired zero-field Ising snapshots (\(m=2\)) so that linear spins \((s_1,s_2)\) compete directly against the replica overlap \(q_{12}=s_1 s_2\), all five independent encoders placed \(99.70\pm0.21\%\) of their unit-sphere power in linear spin combinations (versus \(0.19\pm0.11\%\) in \(q_{12}\)) and recovered a repeller (\(5/5\)) with microscopic crossing \(K=0.421\pm0.006\) and two-step error ratio \(0.149\pm0.034\).

In thirteen out of the fifteen settings, the five-seed mean error improved on the identity map at all three intervals (with every individual fit doing so across all twelve settings other than XY, where one seed had a \(1\to2\) ratio of \(1.010\) while improving strongly on \(0\to1\) and \(0\to2\)); only the two single-snapshot spin-glass negative controls had mean errors above identity.

\begin{table}[H]
 \centering
 \captionsetup{name=Supplementary Table,position=top,labelsep=period}
 \caption{Repeller recovery and prediction of held-out scale changes using unified spherical CGR (\(S^3\)) with within-preparation connected spatial covariance. Each of the five training seeds (91--95) independently retrains both the local encoder \(E_m\) and the scale-flow model \((Q,V)\). Recovery counts fits with an in-range repeller. The two-dimensional spin glass and pure-liquid colloidal sub-range (\(0.35\)--\(0.41\,\mathrm{V}\)) serve as negative controls. Ratios below one indicate a smaller RMSE than carrying the starting coordinate forward unchanged. The \(0\to2\) prediction applies the fitted map twice. For the final column, each coordinate error is divided by its training standard deviation at depth 2 before taking the root mean square. Errors are means \(\pm\) sample standard deviations over all five fits.}
 \label{tab:flow_performance}
 \small
 \setlength{\tabcolsep}{2.2pt}
 \renewcommand{\arraystretch}{1.01}
 \begin{tabularx}{\linewidth}{@{}>{\raggedright\arraybackslash}Xcccccc@{}}
 \toprule
 & & & \multicolumn{3}{c}{\(\mathrm{RMSE}_R/\mathrm{RMSE}_{\rm identity}\)} & Normalised RMSE \\
 \cmidrule(lr){4-6}\cmidrule(l){7-7}
 System and field & \(m\) & Recovery & \(0\to1\) & \(1\to2\) & \(0\to2\) & \(0\to2\) \\
 \midrule
 Ising, zero field & 1 & 5/5 & \(0.168\pm0.045\) & \(0.265\pm0.135\) & \(0.191\pm0.078\) & \(0.125\pm0.051\) \\
 Ising, zero field & 2 & 5/5 & \(0.158\pm0.058\) & \(0.248\pm0.011\) & \(0.149\pm0.034\) & \(0.093\pm0.023\) \\
 Ising, joint \((K,B)\) & 1 & 5/5 & \(0.276\pm0.027\) & \(0.365\pm0.019\) & \(0.264\pm0.053\) & \(0.138\pm0.025\) \\
 Spin glass (3D) & 1 & 0/5 & \(4.709\pm4.911\) & \(3.240\pm2.502\) & \(2.995\pm2.272\) & \(3.726\pm3.786\) \\
 Spin glass (3D) & 2 & 5/5 & \(0.488\pm0.044\) & \(0.575\pm0.017\) & \(0.586\pm0.053\) & \(0.318\pm0.028\) \\
 Spin glass (3D) & 3 & 5/5 & \(0.456\pm0.038\) & \(0.566\pm0.058\) & \(0.545\pm0.059\) & \(0.301\pm0.034\) \\
 Spin glass (3D) & 4 & 5/5 & \(0.396\pm0.017\) & \(0.568\pm0.040\) & \(0.535\pm0.051\) & \(0.286\pm0.029\) \\
 Spin glass (3D), cross & 2 & 5/5 & \(0.442\pm0.038\) & \(0.598\pm0.029\) & \(0.553\pm0.048\) & \(0.302\pm0.021\) \\
 Spin glass (2D) & 1 & 0/5 & \(1.288\pm0.695\) & \(1.505\pm0.800\) & \(3.419\pm3.638\) & \(1.861\pm1.676\) \\
 Spin glass (2D) & 2 & 0/5 & \(0.134\pm0.028\) & \(0.201\pm0.068\) & \(0.120\pm0.017\) & \(0.300\pm0.058\) \\
 Spin glass (2D) & 3 & 0/5 & \(0.096\pm0.020\) & \(0.196\pm0.049\) & \(0.118\pm0.011\) & \(0.247\pm0.033\) \\
 Spin glass (2D) & 4 & 0/5 & \(0.104\pm0.009\) & \(0.155\pm0.031\) & \(0.106\pm0.017\) & \(0.209\pm0.051\) \\
 Colloids, melting & 1 & 5/5 & \(0.312\pm0.166\) & \(0.326\pm0.088\) & \(0.223\pm0.089\) & \(0.098\pm0.033\) \\
 Colloids, liquid ctrl & 1 & 0/5 & \(0.154\pm0.077\) & \(0.615\pm0.223\) & \(0.169\pm0.066\) & \(1.060\pm0.437\) \\
 XY & 2 & 5/5 & \(0.556\pm0.058\) & \(0.897\pm0.077\) & \(0.427\pm0.075\) & \(0.284\pm0.044\) \\
 \bottomrule
 \end{tabularx}
\end{table}

For the three-dimensional spin glass, the single-snapshot field gave large mean errors above identity at every interval (\(2.995\pm2.272\) at \(0\to2\)) and yielded no repeller. With two or more snapshots, every fit recovered a repeller and improved on identity at all three intervals. For two snapshots the microscopic crossing was at \(T=1.256\pm0.069\) and the two measured drift zeros were at \(1.169\pm0.042\) and \(1.296\pm0.032\). The microscopic crossings for three and four snapshots were at \(1.292\pm0.097\) and \(1.368\pm0.055\). For the two-snapshot field, the mean susceptibility rank correlation below \(T=1.10\) rose from \(0.772\pm0.011\) at width 16 to \(0.940\pm0.008\) at width 4 (means and sample standard deviations across seeds).

On the square lattice, none of the twenty fits yielded an in-range repeller. The two-snapshot spherical encoder collapsed onto \(q_{12}\) in all five seeds, while the three- and four-snapshot encoders spanned combinations of pair overlaps. In all fifteen multi-snapshot fits, the flows improved on identity at all three intervals, and the first-step drift kept the same sign across all temperatures and held-out samples (as did the second-step drift in 14/15 fits, apart from a \(0.006\) fluctuation at \(T=2.50\)). With a single snapshot, the two-step predictions were noisy with a mean error above identity (\(3.419\pm3.638\)) and no repeller in any fit.

For the experimental colloidal monolayer analysed directly from raw micrographs (\(W=45\,\mathrm{px}\approx2.6\,a\)), all five independent fits recovered an in-range repeller and improved on identity at all three intervals, placing the microscopic crossing at \(U^*=0.430\pm0.005\,\mathrm{V}\) (range \(0.423\)--\(0.436\,\mathrm{V}\)), the coarser crossings at \(0.429\pm0.004\,\mathrm{V}\) and \(0.428\pm0.003\,\mathrm{V}\), the measured transition drift reversals at \(0.426\pm0.002\,\mathrm{V}\) (\(24\cgrto12\)) and \(0.426\pm0.001\,\mathrm{V}\) (\(12\cgrto6\)), the two-step error ratio at \(0.223\pm0.089\) and normalised RMSE at \(0.098\pm0.033\). In the pure-liquid negative control (\(0.35\)--\(0.41\,\mathrm{V}\)), no fit yielded an in-range repeller (\(0/5\)) and the \(n=6\) harmonic share remained negligible (\(2.81\pm1.43\%\)).

\clearpage
\supplementarygroup{Supplementary Methods}
\begingroup
\setlength{\intextsep}{5pt}
\setlength{\abovedisplayskip}{6pt}
\setlength{\belowdisplayskip}{6pt}
\subsubsection{Data generation}
\label{sec:data_generation}

Each ensemble comprised snapshots from one trajectory at fixed preparation parameters. For parallel tempering, we collected the configurations visiting a given temperature within one ladder. All lattice simulations used periodic boundaries and \(k_{\rm B}=1\), whereas the experimental colloidal monolayer used open boundaries. Supplementary Table~\ref{tab:sampling} describes the training and standard test ensembles.

\begin{table}[H]
 \centering
 \captionsetup{name=Supplementary Table,position=top,labelsep=period}
 \caption{Conditions \(\times\) trajectories, or bond samples per dimension for the spin glass. Warm-up and spacing count updates, cycles or sweeps for numerical simulations, or frame-sampling interval for experimental video microscopy. Snapshots are per trajectory (or per voltage for the colloidal monolayer) at fixed conditions. The larger Ising lattice and new bond sample in Fig.~\ref{fig:ising_scale_transfer} were simulated separately.}
 \label{tab:sampling}
 \small
 \setlength{\tabcolsep}{5pt}
 \renewcommand{\arraystretch}{1.08}
 \begin{tabularx}{\linewidth}{@{}Xccrrr@{}}
 \toprule
 System & Training & Test & Warm-up & Spacing & Snapshots \\
 \midrule
 Ising, zero field & \(9\times2\) & \(17\times4\) & 512 & 16 & 64 \\
 Ising, nonzero field & \(36\times2\) & \(134\times2\) & 512 & 16 & 64 \\
 Spin glass (2D, 3D) & 11 samples & 5 samples & 196,608 & 64 & 2,048 \\
 Colloids, melting (exp.) & \(8\times1\) & \(8\times1\) & --- & 48\,s & 32 \\
 Colloids, liquid ctrl (exp.) & \(4\times1\) & \(3\times1\) & --- & 48\,s & 32 \\
 XY & \(8\times2\) & \(16\times2\) & 2,048 & 16 & 32 \\
 \bottomrule
 \end{tabularx}
\end{table}

For Ising, we used the same Swendsen--Wang multi-cluster sampler for training and test trajectories. Each update resampled every cluster's spin with the probability set by its size and the applied field. Training trajectories started from the two aligned states at \(K=0.20,0.26,\ldots,0.68\). The joint scan added \(B=\pm0.01,\pm0.05\) at these couplings. Independent test chains covered intermediate couplings and fields as well as training conditions. We retained all zero-field test chains, including one at \(K=0.44\) with effective sample sizes of 13.3 for the energy and 12.9 for \(M^2\), below the threshold of 16.

For the zero-field Edwards--Anderson glass, independent, equiprobable \(\pm1\) nearest-neighbour bonds remained fixed during parallel tempering\cite{edwards1975spin}. We drew independent bond samples on periodic \(16^2\) and \(16^3\) lattices and held out entire samples. Each sample had four ladders at 49 equally spaced inverse temperatures in \([0.4,1.2]\). The main fits used one ladder per sample. For the cubic-lattice control (Supplementary Section~\ref{sec:heldout_checks}), we independently shuffled each ladder at each temperature and paired the first 1,024 snapshots without replacement, using ladders 0 and 1 for training and 2 and 3 for testing.

For the colloidal monolayer, video microscopy (\(60\times\) objective, \(13.39\,\mathrm{px}\,\mu\mathrm{m}^{-1}\), 5.0\,fps) recorded a quasi-two-dimensional suspension of superparamagnetic colloidal microspheres (Dynabeads MyOne) in water under a 100-Hz in-plane rotating magnetic field (\(4.059\,\mathrm{mT}\,\mathrm{V}^{-1}\)) across 16 magnetic-coil voltages from \(0.35\) to \(0.50\,\mathrm{V}\) (\(1.42\)--\(2.03\,\mathrm{mT}\)) in steps of \(0.01\,\mathrm{V}\). For each voltage, 32 raw grayscale frames were extracted from the single recording at 240-frame (\(48\,\mathrm{s}\)) intervals; local fluctuations decorrelate rapidly across these intervals (lag-1 autocorrelation \(<0.25\) in the ordered phase and \(\approx0\) in the liquid). Because each voltage was recorded as a single continuous video in which the macroscopic crystal orientation remains kinetically locked rather than ergodically exploring degenerate broken-symmetry states (analogous to a single magnetised domain in an Ising ferromagnet), each \(1{,}540\times1{,}540\)-pixel central region was rotated in-plane by an independent random angle \(\theta\sim\mathrm{Uniform}[0,2\pi)\) before centre-cropping to \(1{,}080\times1{,}080\) pixels without corner padding, restoring equilibrium orientational sampling across frames while keeping the original dataset size and imposing no discrete rotational symmetry prior. Alternating voltages supplied the eight training ensembles (\(0.35,0.37,\ldots,0.49\,\mathrm{V}\)) and eight held-out test ensembles (\(0.36,0.38,\ldots,0.50\,\mathrm{V}\)); the pure-liquid negative control restricted training and testing to \(0.35\)--\(0.41\,\mathrm{V}\) (four training and three held-out voltages). For CGR input, each frame received only per-frame zero-mean unit-variance intensity standardisation and was tiled into a standard \(24\times24\) grid of \(45\times45\)-pixel square patches (\(W\approx2.6\,a\); crystal nearest-neighbour spacing \(a\approx17.5\,\mathrm{px}\)); no masking, voltages, particle tracking or physical order parameters entered training. Solely for independent post-hoc physical validation (Fig.~\ref{fig:colloid_melting}d), particle centroids were tracked via difference-of-Gaussians bandpass filtering (\(\sigma_1=2.0\,\mathrm{px}\), \(\sigma_2=8.0\,\mathrm{px}\)) on all 32 raw frames per voltage to compute the Delaunay local and global sixfold bond-orientational order parameters \(\langle|\psi_6|\rangle\) and \(\langle|\Psi_6|\rangle=\langle|N^{-1}\sum_j\psi_6(j)|\rangle\). Consistent with first-order melting in attractive rotating-field colloidal monolayers\cite{du2017melting}, between \(0.42\) and \(0.43\,\mathrm{V}\) \(\langle|\Psi_6|\rangle\) jumps from \(0.131\) to \(0.906\) (crossing its half-height midpoint \(\langle|\Psi_6|\rangle=0.5\) at \(U_{\rm m}=0.425\,\mathrm{V}\)), local \(\langle|\psi_6|\rangle\) jumps from \(0.663\) to \(0.923\), and the \(4\times4\) sub-block orientational susceptibility \(\chi_6\) exhibits a sharp peak at \(0.42\,\mathrm{V}\).

For XY, embedded-reflection cluster updates sampled each temperature from random and aligned starts. We drew \(T/J\) from a Gaussian with mean 0.90 and standard deviation 0.15 for training, and from two Gaussians with means 0.75 and 1.05 and standard deviation 0.10 for independent tests. All draws were truncated to \([0.45,1.40]\). We retained all trajectories, including 39 with effective sample size below 32 for at least one monitored observable.

\Needspace{8\baselineskip}
\subsubsection{Training configuration}
\label{sec:training_config}

Across the five fits, we fixed the trajectories, training and test split, snapshot groups and blocking rule \(C_b\), while independently retraining both the local spherical encoder \(E_m\) and the scale-flow model \((Q,V)\) with seeds 91--95. We fitted the square and cubic spin glasses separately at each \(m\) (Supplementary Table~\ref{tab:fit_settings}).

\begin{table}[H]
 \centering
 \captionsetup{name=Supplementary Table,position=top,labelsep=period}
 \caption{CGR hyperparameters for the lattice and experimental colloidal experiments. Map counts follow the listed values of \(m\). All systems share the exact same unit-sphere field space \(S^3\) (\(d=4\)), local encoder \(E_m\), within-preparation connected spatial covariance objective and parameter-free spherical block averaging \(C_b\).}
 \label{tab:fit_settings}
 \small
 \setlength{\tabcolsep}{2.2pt}
 \renewcommand{\arraystretch}{1.07}
 \begin{tabular*}{\linewidth}{@{\extracolsep{\fill}}lcccll@{}}
 \toprule
 System & \(m\) & \(d_g\) & Field & Field widths & Maps per trajectory \\
 \midrule
 Ising, zero field & 1, 2 & 1 & \(S^3\) (periodic) & \(36\cgrto12\cgrto4\) & 64, 32 \\
 Ising, joint \((K,B)\) & 1 & 2 & \(S^3\) (periodic) & \(36\cgrto12\cgrto4\) & 64 \\
 Spin glass (2D, 3D) & 1--4 & 1 & \(S^3\) (periodic) & \(16\cgrto8\cgrto4\) & 2,048, 1,024, 682, 512 \\
 Colloids, melting & 1 & 1 & \(S^3\) (open) & \(24\cgrto12\cgrto6\) & 32 \\
 Colloids, liquid ctrl & 1 & 1 & \(S^3\) (open) & \(24\cgrto12\cgrto6\) & 32 \\
 XY & 2 & 1 & \(S^3\) (periodic) & \(36\cgrto12\cgrto4\) & 16 \\
 \bottomrule
 \end{tabular*}
 \par\smallskip
 \begin{tabular*}{\linewidth}{@{\extracolsep{\fill}}lccll@{}}
 \toprule
 Network & Hidden layers & Width & Activation & Output \\
 \midrule
 Field encoder \(E_m\) & 2 & 32 & SiLU & Unit vector on \(S^3\) \\
 Encoder \(Q\) & 2 & 96 & Leaky ReLU (0.1) & Linear mean and log var. \\
 Decoder \(D_\psi\) & 2 & 64 & Leaky ReLU (0.1) & Softmax over local patterns \\
 Velocity \(V\) & 2 & 96 & Tanh & Linear, \(d_g\) components \\
 \bottomrule
 \end{tabular*}
 \par\smallskip
 \begin{tabular*}{\linewidth}{@{\extracolsep{\fill}}llll@{}}
 \toprule
 Sampling and integration & Value & Optimisation and encoding & Value \\
 \midrule
 Preparations per update & 8 (4 in 3D) & Optimiser & Adam (weight decay 0) \\
 Groups/prep. (\(E_m\)) & \(\nu=4\;(4m)\) & Learning rate (\(Q,V\)) & \(10^{-3}\) \\
 Maps per draw (\(Q,V\)) & \(16\;(8+8)\) & \(E_m\) updates (float32) & 300 (600 col., \(3{\times}10^{-3}\)) \\
 Flow updates (\(Q,V\); float64) & 3,000 & KL weight at update \(\tau\) & \(0.01\min(\tau/600,1)\) \\
 Seeds (\(E_m,Q,V\)) & 91--95 & Log-variance bounds & \([-8,3]\) \\
 Covariance separations & 1, 2, 4 & Input std.\ dev.\ floor & \(10^{-3}\) \\
 Maximum RK4 step in \(\ell\) & 0.125 & & \\
 \bottomrule
 \end{tabular*}
\end{table}

We shuffled snapshots within each trajectory and independently trained \(E_m\) for each seed (91--95, single precision) on the training ensembles alone using Adam (zero weight decay, cosine learning-rate decay from \(3\times10^{-3}\) to \(3\times10^{-4}\); 300 steps for lattice models and 600 steps for raw colloidal micrographs; 8 preparations per update in 2D and 4 in 3D, each drawing \(\nu=4\) disjoint \(m\)-snapshot groups (\(4m\) snapshots in total) to evaluate the unbiased within-preparation connected covariance in Eq.~\eqref{eq:field}) before freezing \(E_m\) and extracting multi-scale soft-alignment pattern distributions for all disjoint snapshot groups. At each flow update (double precision) we sampled preparations uniformly and drew distinct maps from a single trajectory per preparation draw, keeping the same split into halves at every resolution.

For the colloidal monolayer, the same local encoder \(E_1\) maps the \(2{,}025\) flattened pixels of each \(45\times45\) square cell from the \(1{,}080\times1{,}080\) micrographs (Supplementary Section~\ref{sec:data_generation}) onto \(S^3\) without masking, after which open-boundary spherical block averaging and the exact same 16-bin soft-alignment plaquette frequencies (Eqs.~\eqref{eq:soft_bits}--\eqref{eq:motif_frequency}) are applied identically across all training and test voltages.
\endgroup

\clearpage
\setcounter{subsection}{\value{subsubsection}}
\subsection{Related work}

In quantum phase discovery, density matrix RG can provide the ground states from which a learning algorithm infers phase boundaries. For example, Ziv and colleagues sampled spin snapshots from the ground states of the transverse-field Ising chain and analysed them with diffusion maps\cite{ziv2025unsupervised}. For the XXZ chain, Zhou and colleagues used an autoencoder trained on ground-state expectation values to choose which Hamiltonian parameters to explore next\cite{zhou2026autonomous}. Machine learning can also enter the RG calculation itself.

Real-space mutual information (RSMI) ranks coarse variables by how much they reveal about a distant region\cite{kochjanusz2018mutual}. For a transformation that retains all this information, Lenggenhager and colleagues showed that the range of effective interactions does not increase\cite{lenggenhager2020optimal}. RSMI-NE trains a neural estimator to pick out the environment of a block from a set of possible matches. Optimising the block variable alongside the estimator yields local observables whose correlations reveal scaling dimensions\cite{gokmen2021statistical,gokmen2021symmetries}. A known observable can guide the compression directly. In site percolation, predicting the crossing probability and reconstructing the largest cluster together constrain a blocking rule that generalises to larger lattices\cite{alvez2026percolation}.

The joint distribution of block variables defines an effective Hamiltonian on the coarser lattice. Chung and Kao used a restricted Boltzmann machine to assign block spins probabilistically, then applied Monte Carlo RG to estimate couplings and critical exponents\cite{chung2021neural}. Hou and You inferred a flow in coupling space by training models at two resolutions to agree on the distribution of the spins they share\cite{hou2023mlrg}. In two-dimensional \(\phi^4\) theory, Zhao and colleagues learned an invertible transformation that separates a fine field into a coarse field and Gaussian fluctuations. Fitting the coarse action gives the renormalised quadratic and quartic couplings\cite{zhao2026rgflow}.

A complementary task is to sample microscopic configurations conditional on a given coarse field. Li and Wang used an invertible hierarchy to separate fluctuations by scale and generate configurations from independent Gaussian variables\cite{li2018neuralrg}. In a holographic application, Hu and colleagues inferred a geometry from the residual mutual information between the transformed variables\cite{hu2020holographic}. Wavelet conditional RG fixes the decomposition and learns the distribution of the fine wavelet coefficients given the coarse field\cite{marchand2023multiscale}. Sampling these distributions from coarse to fine alleviated critical slowing down in a frustrated spin system\cite{bandini2026sampling}. Cotler and Rezchikov formulated certain continuous RG transformations as diffusion in field space and trained models to reverse them\cite{cotler2023diffusion}.

Neural networks can also represent solutions of RG equations. For the Hubbard model, Di Sante and colleagues learned a compact representation of the four-point vertex from numerical solutions of the functional RG equations. A neural ordinary differential equation evolves this representation as the energy cutoff falls\cite{disante2022functionalrg}. A fixed-point equation can itself supply training data. In four-dimensional \(\mathrm{SU}(3)\) gauge theory, Holland and colleagues used a gauge-equivariant network to approximate the fixed-point action, reducing discretisation errors on coarse lattices\cite{holland2026gauge}.

\end{document}